\documentclass[a4paper]{article}
\usepackage[font=scriptsize,labelfont=bf]{caption}
\usepackage{subcaption} % For subfigures
\usepackage{graphicx} % Required for inserting images
\graphicspath{{./}{figures/}}
\usepackage{amsmath} % For equation* environment
\usepackage{amssymb}
\usepackage{hyperref}  % hyperlinks
\usepackage[capitalise,nameinlink]{cleveref}
\usepackage{xcolor} % For \textcolor
\usepackage{tabularx}
\usepackage{gensymb}
\usepackage{booktabs}
\usepackage{microtype}
\usepackage{siunitx}
\usepackage{authblk}
\usepackage{pdfpages}
\usepackage{float} % Provides the [H] float specifier to place figures exactly here
\usepackage{comment}
\usepackage{fancyhdr}

\fancypagestyle{plain}{%
  \fancyhf{}%
  \fancyfoot[C]{\scriptsize \textcopyright\ Crown Copyright 2026, the Met Office}%
}

\title{Technical overview and architecture of the FastNet Machine Learning weather prediction model, version 2.0 (global deterministic)}
\date{December 2026}

\author[*1+]{Evangeline Corcoran}
\author[*2] {Simon Boardman}
\author[$\ast$2]{Matthew Burnand}
\author[*2] {Carlo Cafaro}
\author[$\ast$2]{James Chappell}
\author[$\ast$1]{Eric G. Daub}
\author[$\ast$2]{Tom Dunstan}
\author[$\ast$1]{Noushin Eftekhari}
\author[$\ast$2]{Anna-Louise Ellis}
\author[*2] {Roger Harbord}
\author[*2] {Chris Harris}
\author[*2] {Molly James}
\author[$\ast$1]{Manvendra Janmaijaya}
\author[$\ast$2]{Sam Madge}
\author[*2] {Joel Miller}
\author[$\ast$1]{Oliver T Strickson}
\author[*1]{Christos Vlahos}
\author[*2] {Beth J. Woodhams}
\author[2] {Karina Bett-Williams}
\author[2]{Jack Bowyer}
\author[1]{Alejandro Coca-Castro}
\author[1]{J. Scott Hosking}
\author[2]{Julian T Heming}
\author[1]{Soukayna Mouatadid}
\author[1]{David Salvador-Jasin}
\author[1]{Nathan Simpson}
\author[2]{David Walters}

\affil[1]{The Alan Turing Institute, London, UK}
\affil[2]{Met Office, Exeter, UK}
\affil[$\ast$]{Equal Contribution}
\affil[+]{Corresponding Author, ecorcoran@turing.ac.uk}

\begin{document}
\includepdf[pages=-,pagecommand={\thispagestyle{fancy}}]{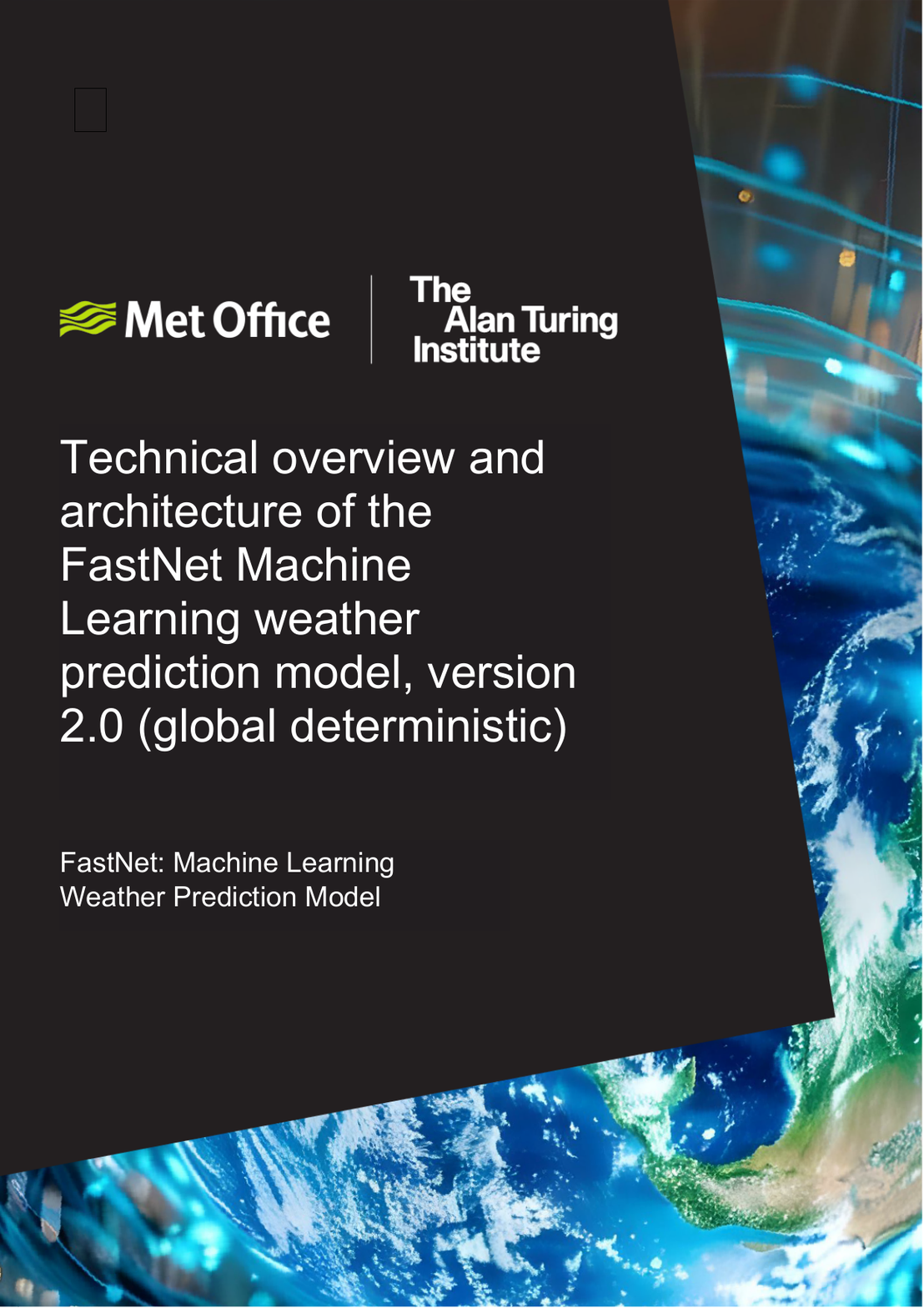}
\maketitle

\newpage

\abstract{Machine learning weather prediction (MLWP) models can rival physics-based forecasts at a fraction of the computational cost, but they tend to smooth out small-scale structure and damp extremes, and efforts to address this, including in our own FastNet v1.1, have typically combined several specialised loss terms, each of which adds tuning effort and training cost. Here we present FastNet version 2.0, a global medium-range MLWP model developed jointly by the Alan Turing Institute and the Met Office. FastNet v2.0 uses a graph-transformer encode-process-decode architecture to produce deterministic 10-day forecasts at N320 ($\approx$31\,km) resolution, and now also predicts total precipitation, convective precipitation and vertical velocity. Its central change is a single scale-aware training loss based on the dual-tree complex wavelet transform. This one objective does the work of the specialised loss terms that FastNet v1.1 used to reduce high-wind-speed errors and mesh-scale artefacts: adding those terms back gives little or no improvement in headline metrics, while increasing training cost by about 45\%. On 2023 forecasts not seen in training, regridded to 1.5\degree, FastNet v2.0 substantially outperforms v1.1, with the largest gains for geopotential height and upper-level fields, although 2-metre temperature skill is reduced. Relative to the operational Met Office Unified Model (UM) Global Model forecast, it achieves approximately 13\% lower root mean square error (RMSE) on average when FastNet v2.0 is verified against ERA5 and UM Global forecast is verified against its own analyses. FastNet v2.0 is simpler, cheaper to train and more skilful than its predecessor, and is the foundation for the FastNet ensemble and regional forecasting models now in development}

\section{Introduction}

Machine learning weather prediction (MLWP) has changed what is possible in medium-range forecasting. Models trained on reanalysis data, such as GraphCast \cite{graphcast} and AIFS \cite{Lang2024}, now produce forecasts competitive with operational physics-based systems at a fraction of the computational cost. For national weather services, this opens the way to faster, cheaper forecasts that can complement existing operational systems. It also raises a practical question: which design choices make these models both accurate and physically realistic, at a cost that allows rapid development?

FastNet models are developed jointly by the Met Office and the Alan Turing Institute, with the aim or our collaboration being to build a data-driven numerical weather prediction (NWP) system that can provide operational medium-range forecasts at substantially lower computational cost than physics-based systems. FastNet v1.0 \cite{daub2025fastnetv1} showed that a relatively lightweight encode-process-decode graph neural network (GNN), trained on the European Centre for Medium-Range Weather Forecasts (ECMWF) ERA5 reanalysis for 1980--2021 and evaluated on held-out 2022 data, can exceed the skill of the operational Met Office Unified Model (UM) global deterministic model across most variables and lead times. It mapped atmospheric fields from a reduced Gaussian grid to a multi-scale icosahedral mesh, processed them by message passing, and decoded six-hour increments back to the grid, at both O96 ($\approx 1^\circ$, $\approx 100\,\mathrm{km}$) and N320 ($\approx 0.25^\circ$, $\approx 31\,\mathrm{km}$) resolution.

Like other deterministic MLWP models \cite{subich_fixing_2025, keisler2022}, FastNet v1.0 had three weaknesses: forecasts become progressively smoother at longer lead times, high wind speeds are underpredicted, and non-physical mesh-scale artefacts appearing in derived quantities such as geostrophic wind. FastNet v1.1 \cite{dunstan2026fastnetv11} addresses these with three loss modifications: (i) a modified spherical harmonic loss (MSH) \cite{subich_fixing_2025} to reduce spectral damping, (ii) horizontal-gradient terms to suppress mesh imprinting, and (iii) a wind representation that decouples speed and direction. This improves spectral fidelity, reduces mesh artefacts, gives better wind-speed distributions and extremes, and improves long-rollout stability, while keeping RMSE comparable to v1.0. But it does so by adding terms to the training objective.

Here we present FastNet-2.0-det-global, which asks whether a single, scale-aware objective can achieve the same realism more simply, while improving skill. FastNet-2.0-det-global is trained on ERA5 for 1980--2022 inclusive and evaluated on 2023. Its main contributions are:
\begin{itemize}
  \item \textbf{A single wavelet-based loss.} Training uses a loss based on the dual-tree complex wavelet transform \cite{Chappell2026ScaleAware}, which compares forecasts and targets by scale, location and orientation. We show that adding v1.1's horizontal-gradient and wind-representation terms on top of it brings no clear benefit, at substantially higher training cost, so the FastNet-2.0-det-global model uses the wavelet loss alone.
  \item \textbf{A graph-transformer architecture in the Anemoi framework.} v2.0 replaces message passing in the processor with graph-transformer attention components, and is the first FastNet model built in ECMWF's Anemoi framework, aligning it with operational MLWP development.
  \item \textbf{New forecast variables.} Total precipitation (`tp'), convective precipitation (`cp') and vertical velocity (`w') are now output as diagnostic variables.
  \item \textbf{Evaluation against FastNet v1.1 and the operational Met Office Global Model} on 2023 forecasts, using two independent verification workflows, plus tropical cyclone verification and a Storm Babet case study.
\end{itemize}

FastNet-2.0-det-global produces skilful forecasts across a range of variables and lead times, improves substantially on v1.1, and achieves approximately 13\% lower root mean square error (RMSE) on average than the Met Office global deterministic model when FastNet-2.0-det-global is verified against ERA5 and the Met Office global model is verified against its own analyses. It is also the foundation for the next generation of FastNet models, including global ensembles and regional models.

The report is structured as follows. First, we provide an overview of the FastNet-2.0-det-global model and the technical developments introduced relative to FastNet v1.1, this is split across sections describing the data used ('Data'), variables included in model input and output ('Variables'), model architecture ('FastNet-2.0-det-global Model Architecture'), model training ('Training'), and model evaluation ('Evaluation'). We then present an evaluation of the impact of additional loss-function modifications and discuss the evidence supporting the selection of the wavelet-based loss as the final training objective for FastNet-2.0-det-global. Next, we evaluate the performance of FastNet-2.0-det-global using deterministic verification metrics computed from regridded forecasts over 2023 and compare its performance against both FastNet v1.1 and the operational Met Office Global Model. Finally, we conclude with a discussion of planned future evaluation activities and the roadmap towards the development and release of global ensemble and regional FastNet models.

\section{Data}

\subsection{ERA5}

FastNet v2.0 is trained and evaluated on the ERA5 reanalysis data set provided by ECMWF, which provides a comprehensive snapshot of historical weather on a global spatial grid. ERA5 is produced by assimilating weather observations with ECMWF's Integrated Forecast System (IFS) physical model using the 4D-Var method \cite{rabier-4dvar}. Reanalysis methods use observations received both during and after the assimilation time window to constrain the state of the atmosphere at a given time and thus provides a comprehensive estimate of historical weather based on available observational data. ERA5 also uses a fixed model specification for the full dataset, rather than operational analyses which are based on a model that undergoes regular updates and improvements over time. FastNet v2.0 uses data on 13 pressure levels taken at 6 hour time snapshots from the ERA5 archive. We use ERA5 on its native reduced Guassian N320 grid, with an approximate grid spacing of 31 km, for model training. We perform evaluation on data regridded to 1.5 degrees via bilinear interpolation.

The capabilities of FastNet v2.0 are constrained by the known limitations of the ERA5 dataset. These include a known bias of underestimating extreme winds and a limited capability to accurately predict fine-scale weather structures such as a localised convective precipitation due to the grid resolution of \~31km \cite{dulac2024era5cnrmtracker}. 

\subsection{Met Office deterministic global model data}

The Met Office Global deterministic global model is a global configuration of the physics-based Met Office Unified Model (UM) which is used for numerical weather prediction across the entire globe. In this report, the version that was operational in 2023---using the GC4 coupled ocean-atmosphere conifguration \cite{xavier_GC4}, including the GA8.0GL9.0 atmosphere-land configuration \cite{gmd-19-1473-2026}---is used. The model inputs and outputs data at $\approx$10km (0.09$^\circ$) spatial resolution (2560 x 1920 grid points). The model is initialised from atmospheric analyses produced through hybrid four-dimension variation data assimilation (hybrid 4D-Var) that blends a short-range forecast from the previous cycle with observations \cite{clayton2013operational}. When evaluating performance of FastNet v2.0 compared to the Met office global model, the former is verified against ERA5 and the latter against its own analysis.

\subsection{Variables}

FastNet models include forcing, prognostic and diagnostic variables. The forcing variables are external factors or physical mechanisms that drive changes in the state of the atmosphere. These variables are input-only, and are computed ahead of time. Forcing variables in FastNet v2.0 include; land-sea mask, orography, top of atmosphere solar radiation, time, and latitude/longitude variables. Prognostic variables are taken as input by the model and are also produced as output. The diagnostic (output-only) variables in FastNet v2.0 are vertical velocity, convective as well as total precipitation. Some diagnostic and prognostic variables are represented on a single two-dimensional field (surface variables) while others have their vertical structure represented on on atmospheric pressure levels.

The full set of variables used in FastNet v2.0 are shown in Table~\ref{tab:fastnet_variables}. This includes forcing, pressure-level variables defined on the full set of pressure levels, and near surface variables. Pressure-level variables are defined at the indicated pressure levels. This gives a full set of $13 + (5\times13 + 7) = 85$ input variables  and $(5\times13 + 7) + (1\times13 + 2) = 87$ output variables at each grid point.
 
\begin{table*}[t]
\footnotesize
\centering
\caption{Variables used in FastNet O96 and N320 training. New variables are shown in bold.}
\begin{tabularx}{\textwidth}{p{0.48\textwidth}Xl}
\toprule
\textbf{Variable} & \textbf{Level} & \textbf{Input/Output} \\
\midrule
Geopotential\newline
Horizontal wind, zonal and meridional components\newline
Specific humidity \newline Temperature &Pressure levels (hPa):\newline 50, 100, 150, 200, 250, 300, 400, 500, 600, 700, 850, 925, 1000 &Both\\
\midrule
\textbf{Vertical velocity} &Pressure levels (hPa):\newline 50, 100, 150, 200, 250, 300, 400, 500, 600, 700, 850, 925, 1000 &Output-only\\
\midrule
Surface pressure \newline Mean sea-level pressure \newline Skin temperature \newline 2m temperature \newline 2m dewpoint temperature \newline 10m horizontal wind, zonal and meridional components &Surface &Both\\
\midrule
\textbf{Total precipitation}\newline \textbf{Convective precipitation} &Surface &Output-only\\
\midrule
Land-sea mask\newline Orography \newline Standard deviation of sub-grid orography \newline Slope of sub-scale orography \newline Top-of-atmosphere solar radiation \newline Solar hour angle (cos and sin) \newline Time of year (cos and sin) \newline Latitude (cos and sin) \newline Longitude (cos and sin) &Surface &Input-only \\
\bottomrule
\end{tabularx}
\label{tab:fastnet_variables}
\end{table*}

\subsection{Data Pre-processing and Normalisation}

Training data from each pressure level (including surface-level variables) are separately standardised over latitude, longitude and time. Most variables are transformed to have zero mean and unit standard deviation; however, \texttt{tp}, \texttt{cp} and \texttt{q\_*} are only normalised by their standard deviation (no mean removal) to preserve the zero lower bound. Surface orography and related fields (\texttt{z}, \texttt{sdor}, \texttt{slor}) are rescaled to the unit interval. Finally, to enforce physical non-negativity/consistency, \texttt{tp} and \texttt{q\_*} are ReLU-bounded (cf. AIFS; \cite{Lang2024}), and \texttt{cp} is fractionally bounded so that it always lies in $[0,1]\,\texttt{tp}$ (i.e. it cannot exceed \texttt{tp}). Land-sea mask, solar hour angle, time of year, latitude, and longitude require no change as they are already suitably normalised.

\section{FastNet-2.0-det-global Model Architecture}

\begin{figure}[t]
    \centering
    \includegraphics[width=0.95\linewidth]{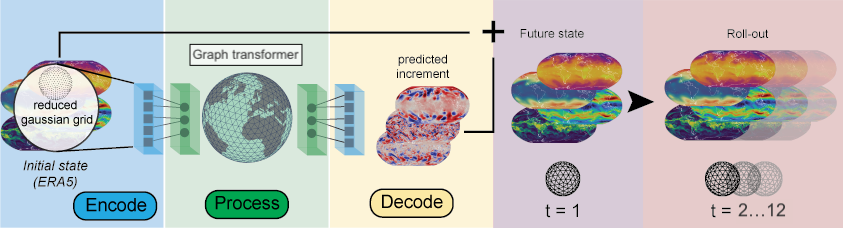}
    \caption{Schematic overview of the FastNet v2.0 encode-process-decode architecture, graph-transformer attention and rollout to 12 time steps.}
    \label{fig:fastnet_v2_diagram}
\end{figure}

FastNet v2.0 represents a substantial evolution of the FastNet modelling system relative to FastNet v1.1. While the model retains the overall encode-process-decode architecture introduced in earlier FastNet versions, several core architectural components have been redesigned. In particular, FastNet v2.0 is implemented within the ECMWF Anemoi framework and replaces the message-passing graph neural netrwork (GNN) architecture used in v1.1 with graph-transformer \cite{Lang2024} components throughout the encoder, processor and decode networks (see Fig.~\ref{fig:fastnet_v2_diagram}). Detailed descriptions of the original FastNet v1.0 and FastNet v1.1 developments are provided by Daub et al.\cite{daub2025fastnetv1} and Dunstan et al. \cite{dunstan2026fastnetv11} respectively; only the architectural differences introduced in v2.0 are detailed in this report.

The major changes introduced in FastNet v2.0 relative to FastNet v1.1, described in details in the following sub-sections, are:
\begin{enumerate}
    \item Migration to the ECMWF Anemoi framework
    \item Graph-transformer processor and cutoff radious encoder replacing GNN message passing processor and nearest neighbour encoder.
    \item Wavelet-based loss replacing the v1.1 MSH loss and gradient loss combination
    \item Expanded variable set including precipitation and vertical velocity
    \item Revised staged training schedule with extended N320 rollout fine-tuning out to 12 lead times
\end{enumerate}

\subsection{Migration to Anemoi Framework}

FastNet v2.0 is the first FastNet generation developed within the ECMWF Anemoi machine-learning weather prediction framework. This transition provides a common infrastructure for model training, inference and deployment while enabling closer alignment with broader developments in operational machine-learning weather prediction models. 

The move to Anemoi also allows for separate dataset-specific encoding and decoding components from a shared latent atmospheric representation. This design facilitates incorporation of additional datasets and supports the future integration of operational Met Office analyses alongside ERA5 though we have not depended on this facility for the global deterministic version of FastNet v2.0.

\subsection{Graph-Transformer Architecture}

The most significant architectural change in FastNet v2.0 is the replacement of the message-passing GNN architecture used in FastNet v1.1 with graph-transformer networks.

As in previous FastNet versions, atmospheric fields are first encoded from their native grid representation onto a latent spherical mesh, processed within the latent space, and then decoded back to the target prediction grid. However, instead of relying on repeated local message-passing operations, FastNet v2.0 employs transformer-based attention mechanisms operating on graph-structured latent representations. Both FastNet v2.0 and FastNet v1.1 use a single unified triangular icosahedral mesh with multi-scale graph connections similar to GraphCast \cite{graphcast}. In FastNet v2.0 a cutoff radius encoder is used in place of a nearest neighbour encoder in FastNet v1.1.

The graph-transformer architecture improves the model's ability to represent long-range interactions and multiscale atmospheric dependencies while maintaining compatibility with irregular spherical meshes \cite{Price2025}. This design is closely aligned with recent developments in operational machine-learning forecasting models such as AIFS \cite{Lang2024}.

Despite these changes, the overall modelling paradigm remains unchanged: FastNet v2.0 continues to use an autoregressive residual formulation in which the model predicts six-hour increments to the atmospheric state, which are then recursively fed back into the model to generate longer forecasts. 

\subsection{Expanded Forecast Variables}

FastNet v2.0 extends the set of variables predicted by the model beyond those available in v1.1. Newly incorporated variables are: 

\begin{itemize} 
    \item Total precipitation,
    \item Convective precipitation,
    \item Vertical velocity. 
\end{itemize}

The introduction of precipitation variables expands the operational utility of the model and enables direct optimisation of forecast skill for precipitation-related applications. 

\section{Training}

The training strategy used in FastNet v2.0 follows the staged curriculum-learning method similar to the approach described by Nipen et al.~\cite{Nipen2026StretchedGrid}, but introduces major changes in both the training data configuration and optimisation objective. 

\subsection{Progressive Resolution Training}

FastNet v2.0 is trained using a multi-stage schedule in which model complexity is increased progressively (Table~\ref{tab:fastnet-training-stages}). Model training was completed using a combination of GH200 GPUs on Isambard HPC~\cite{McIntoshSmith2024IsambardAI} and A100 GPUs provided by Microsoft Azure.

\begin{table}[t]
  \centering
  \caption{Training configuration for the three-stage FastNet v2.0 curriculum (trained on a combination of GH200 and A100 GPUs).}
  \label{tab:fastnet-training-stages}
  \begin{tabular}{lccc}
    \toprule
    & Stage 1 & Stage 2a & Stage 2b \\
    \midrule
    Dataset & ERA5 & ERA5 & ERA5 \\
    Global data grid & O96 & N320 & N320 \\
    Grid resolution & $\approx\SI{100}{\kilo\metre}$ & $\approx\SI{30}{\kilo\metre}$ & $\approx\SI{30}{\kilo\metre}$ \\
    Mesh refinement levels & 5 & 6 & 6 \\
    Rollout steps & 1 & 1 & 1--12 \\
    Training period & 1980--2022 & 1980--2022 & 1980--2022 \\
    Training iterations & \num{100000} & \num{50000} & \num{18000} \\
    Learning rate & \num{2e-3} & \num{3.2e-4} & \num{2.5e-5} \\
    Warm-up iterations & \num{1000} & \num{100} & \num{100} \\
    Batch size & \num{128} & \num{32} & \num{32} \\
    Total number of GPUs used for training & \num{16} & \num{32} & \num{32} \\
    Total GPU hours & \num{540} & \num{720} & \num{1300} \\
    \bottomrule
  \end{tabular}
\end{table}

Training begins on ERA5 data on O96 reduced Gaussian grid before transitioning to native N320 ERA5 data. This staged approach allows the model to first learn large-scale atmospheric dynamics at lower computational cost before adapting to higher-resolution structure. The N320 training stage also introduces a corresponding increase in processor mesh refinement. The mesh refinement level (number of recursive subdivisions of the icosahedron used to construct the latent mesh) changes from five times for the O96 training stage to six times for the N320 training stage, corresponding to an average node spacing of $\approx$110km in the latent mesh. 

The FastNet v2.0 training schedule consists of \num{100000} iterations at O96 resolution followed by \num{50000} iterations at N320 resolution using single-step forecasts. Only after these \num{150000} iterations is the model fine-tuned autoregressively, with rollout lengths progressively increased from 1 to 12 forecast steps over a final \num{18000} training iterations. This curriculum-learning strategy improves forecast stability over extended lead times and reduces degradation arising from autoregressive error accumulation. 

\subsection{Wavelet-Based Loss Function}

The principal methodological change in FastNet v2.0 is the adoption of a loss function based on the dual-tree complex wavelet transform (DTCWT) the primary optimisation objective \cite{Chappell2026ScaleAware}. 

FastNet v1.1 demonstrates the importance of physically informed loss functions through the use of modified spherical harmonic losses, gradient penalties, and alternative wind representations \cite{dunstan2026fastnetv11}. While those approaches successfully improve spectral fidelity and reduce artefacts, they remain based on globally supported spectral representations.

FastNet v2.0 instead employs a wavelet-based loss that decomposes prediction and targets fields jointly by scale, spatial location and orientation. The resulting objective evaluates forecast agreement using both amplitude-sensitive and coherence-sensitive error terms across multiple spatial scales. 

The compact spatial support of the wavelet basis yields substantially more localised training signals than Fourier or spherical-harmonic-based approaches while still directly constraining multiscale forecast structure. This enables the model to preserve fine-scale atmospheric variability without sacrificing the spatial accuracy required for deterministic forecasting.

The wavelet-based objective provides an explicitly scale-aware training framework \cite{Chappell2026ScaleAware}. By decomposing forecast errors into contributions from multiple spatial scales, it allows the optimisation process to constrain both large-scale circulation and finer-scale variability within a single objective function.

As shown by Chappell et al. \cite{Chappell2026ScaleAware}, this helps preserve realistic spatial variability across forecast fields. Applied to the global model considered here, the same scale-aware constraint reduces excessive smoothing and mesh-scale artefacts while improving the representation of resolved multi-scale structure.

\subsection{Additional Loss Function Modifications from FastNet v1.1}

We compare the predictive skill of FastNet v2.0 against `wvlt-hgr-aw' a model that is identical except additional loss functions to incorporate horizontal gradients and alternative winds as described in \cite{dunstan2026fastnetv11} to evaluate whether these loss function modifications provide additional performance benefits beyond those observed by introducing wavelet-based loss. This model with additional loss function modifications is referred to in all following plots and analyses as `wvlt-hgr-aw'.

The additional horizontal gradient regularisation and alternative winds components used in the `wvlt-hgr-aw' configuration introduce a noticeable increase in training cost relative to the baseline FastNet v2.0 model, while having negligible impact on memory requirements. Profiling found that training throughput was $\approx 45\%$ slower when all loss function modifications were included. Peak reserved GPU memory differs by less than 1\% in both cases (approximately 36.6--36.9 GB), well within the available device memory on both platforms (A100 cards with 80 GB and H100 cards with 94 GB), indicating that the additional loss terms primarily increase computational cost rather than memory consumption.

\section{Evaluation}

We use two independent verification workflows to evaluate our forecasts against 2023 data as test data; the FastNet Evaluation component, a dedicated evaluation framework developed alongside FastNet v2.0 centred on the \textbf{fastnet-evaluate} package, and routine and extended evaluation carried out by the Met Office FastNet Evaluation team. In this report, results comparing FastNet v2.0 to FastNet v1.1 and 'wvlt-hgr-aw' were produced using the FastNet evaluation componenet, and results comparing FastNet v2.0 to the Met Office Operational Global model and case studies were produced using Met Office extended routine and evaluation.

The 2023 data is also used for validation, but because the last model checkpoint after the end of the set number of training iterations is used rather than the checkpoint with the best loss on the validation data, there is minimal bias towards the 2023 dataset.

\subsection{Verification using FastNet Evaluation Component}

The evaluation system interfaces directly with \textbf{anemoi-inference}, allowing forecasts from Anemoi-based models to be generated and evaluated on-the-fly without first writing forecast fields to disk. The framework is subsequently extended to ingest externally generated forecasts, enabling direct comparison between FastNet forecasts and operational forecasts such as the Met Office Global model. The software is intended to provide a reusable evaluation capability for future FastNet and Anemoi-based model development.

In this report we use this evaluation method to compare FastNet v2.0 to FastNet v1.1 and the FastNet `wvlt-hgr-aw'. 

We compute the full rollout for all forecast valid times in 2023, re-gridding the outputs of all three FastNet model versions (v2.0, v1.1, and `wvlt-hgr-aw') from the ($\approx$31~km) N320 grid to a $1.5\degree$ latitude-longitude grid using bilinear interpolation. Each grid point is area weighted when computing each metric to ensure performance in polar regions does not bias the results.

The predictions produced by the three versions of FastNet (v2.0, v1.1, and `wvlt-hgr-aw') are then compared against ERA5 data as ground truth and root mean-square-error (RMSE), anomaly correlation coefficient (ACC), and standard deviation of the forecast anomaly (SDAF) metrics are computed. Evaluation is done using a suite of atmospheric and surface variables as noted in the following.

\subsection{Verification using Met Office Routine and Extended Evaluation}

The FastNet Evaluation team develops and maintains an evaluation workflow which runs a variety of ML models from consistent initial conditions, standardises the data, calculates verification metrics using the software package MET \cite{jensen_met_2025} and the python wrappers in METplus \cite{jensen_metplus_2024} and plots verification results using VerPy. In this analysis, the FastNet v2.0 data was provided by the FastNet Development team and the workflow is only used to standardise and verify the data. However, the data for FastNet v1.1 comparison (in sections \ref{sec:GMcomp}--\ref{sec:babet}) is produced by retrieving ERA5 initial conditions and running inference in the workflow. The operational Met Office global forecast is retrieved and standardised by the workflow. Sections \ref{sec:GMcomp}--\ref{sec:babet} only include forecasts initialised every 3 days at 00Z for 2023, starting on 1st January. Unless otherwise stated, all data is presented on a regular 0.25 degree grid.

\section{Results}
\label{sec:results}

\subsection{Comparisons with equivalent model with additional loss function modifications `wvlt-hgr-aw'}

\begin{figure}[H]
    \centering
    \includegraphics[width=1\linewidth]{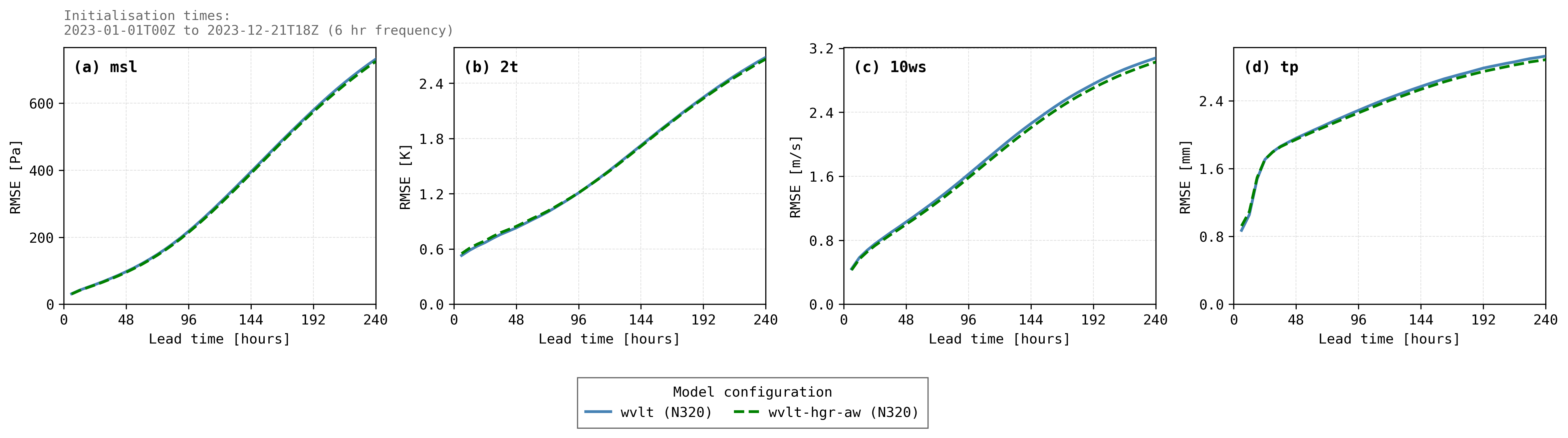}
    \caption{Global RMSE as a function of forecast lead time for surface variables comparing the baseline FastNet v2.0 configuration (wvlt; blue) with a variant incorporating horizontal gradient information and an alternative wind representation (wvlt-hgr-aw; dashed green). Forecasts are initialised every 6 hours between 1 January and 21 December 2023. The two configurations exhibit very similar performance across all variables. Inclusion of horizontal gradients and alternative wind features produces modest reductions in RMSE for 10-m wind speed and total precipitation, particularly at medium-to-long lead times, while differences in mean sea-level pressure and 2-m temperature remain negligible. Overall, the modifications yield incremental improvements without materially changing model skill.}
    \label{fig:RMSE_surface_hgr_aw}
\end{figure}

\begin{figure}[H]
    \centering
    \includegraphics[width=1\linewidth]{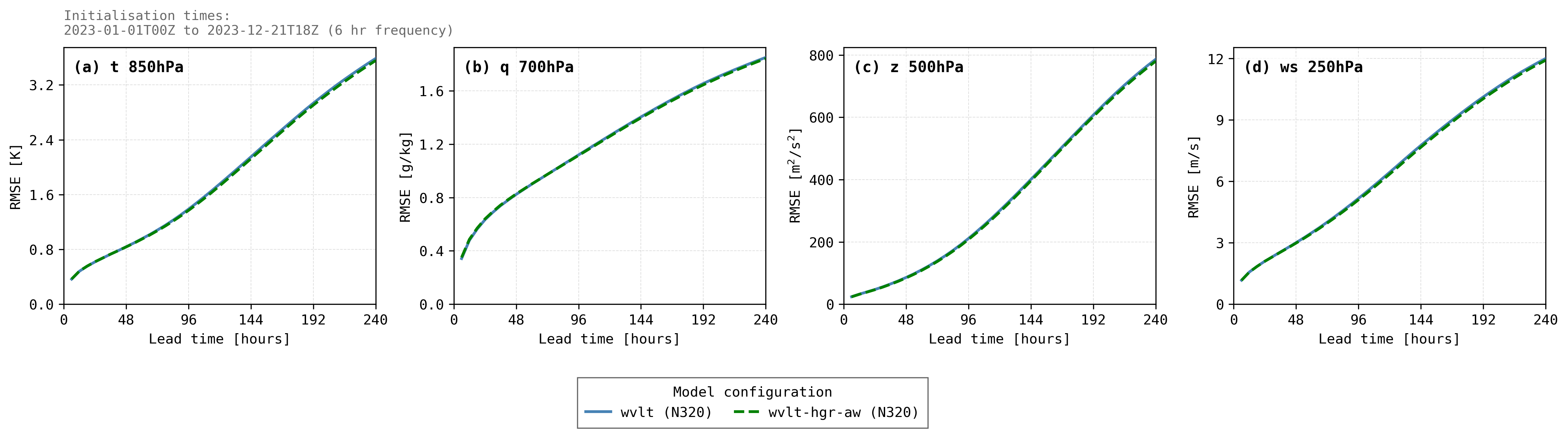}
    \caption{Global RMSE as a function of lead time for selected upper-air variables: temperature at 850 hPa (t850), specific humidity at 700 hPa (q700), geopotential height at 500 hPa (z500), and wind speed at 250 hPa (ws250). Results are shown for the baseline FastNet v2.0 wavelet model (wvlt, blue) and the HGR-augmented model (wvlt-hgr-aw, dashed green), evaluated against ERA5 over 2023 using 6-hourly initialisations. The two configurations exhibit almost indistinguishable error growth across the full 10-day forecast range. Minor differences remain substantially smaller than the absolute forecast errors and are not visually distinguishable at this scale.}
    \label{fig:RMSE_upper_hgr_aw}
\end{figure}

Comparative performance is measured by RMSE using forecast valid times for the entirety of 2023 regridded to 1.5 degrees via bilinear interpolation with performance for surface variables shown in Fig.~\ref{fig:RMSE_surface_hgr_aw} and upper-air variables in Fig.~\ref{fig:RMSE_upper_hgr_aw}. The same set of surface and pressure-level variables used for comparison of FastNet 2.0 to FastNet 1.1 are used in this analysis. FastNet 2.0 shows similar performance to `wvlt-hgr-aw' across all variables. 

\begin{figure}[p]
    \centering
    \includegraphics[angle=90,origin=c,height=0.72\textheight,keepaspectratio]{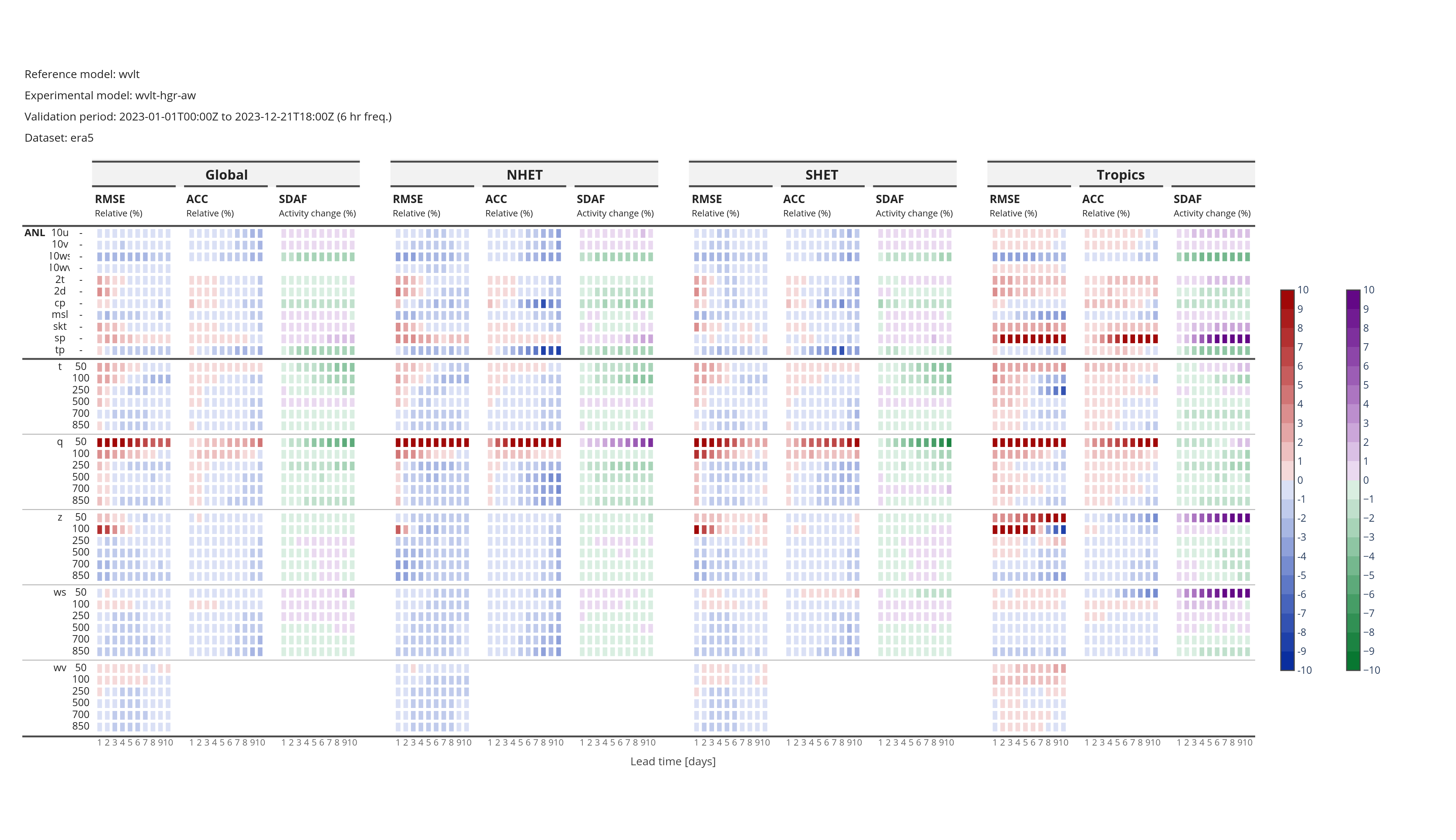}
    \caption{\textbf{Regional scorecard comparing the \textit{wvlt-hgr-aw} model against the baseline FastNet v2.0 (\textit{wvlt}) across surface and upper-air variables for global, Northern Hemisphere extratropics (NHET), Southern Hemisphere extratropics (SHET), and tropical regions.} Colours indicate percentage changes relative to the reference model, with blue denoting improvements in RMSE and ACC, red denoting degradations, green indicating higher forecast activity (SDAF), and purple denoting lower forecast activity.}
    \label{fig:ACCvhgr}
\end{figure}

We also compare both FastNet v2.0 and `wvlt-hgr-aw' using RMSE, ACC and standard deviation of the analysis-forecast differences (SDAF) metrics globally and for several sub-regions in Fig.~\ref{fig:ACCvhgr}. Metric definitions (including the SDAF calculation) are provided in Appendix~\ref{app:metrics}.

Comparisons are made globally, for Northern Hemisphere Extra-Tropics (NHET), Southern Hemisphere Extra-Tropics (SHET), and Tropics (definitions in Appendix~\ref{app:metrics}) for a range of surface and pressure-level variables. Comparisons are made for the same regions and variables as in the FastNet v1.1 comparison. As shown in Fig.~\ref{fig:ACCvhgr} the `wvlt-hgr-aw' model exhibits only small changes in RMSE and ACC relative to the baseline FastNet v2.0 model (`wvlt'). The `wvlt-hgr-aw' model displays worse performance for humidity at 50hPa and in the Tropics region. Relative to the FastNet 2.0 (`wvlt') model, `wvlt-hgr-aw' produces a pronounced increase in tropical dynamical activity, particularly in precipitation, surface temperature, near-surface wind speed, and upper-level geopotential. However, this elevated SDAF is not accompanied by consistent improvements in RMSE and ACC. The `wvlt-hgr-aw' model exhibits increased ACC alongside degraded RMSE for many variables which indicate that the `wvlt-hgr-aw' modifies the spatial organisation of features more than it improves their amplitude accuracy. Overall `wvlt-hgr-aw' appears to increase tropical SDAF activity without delivering a clear skill gain in standard metrics.

\subsection{Comparisons with FastNet v1.1}

\begin{figure}[H]
    \centering
    \includegraphics[width=1\linewidth]{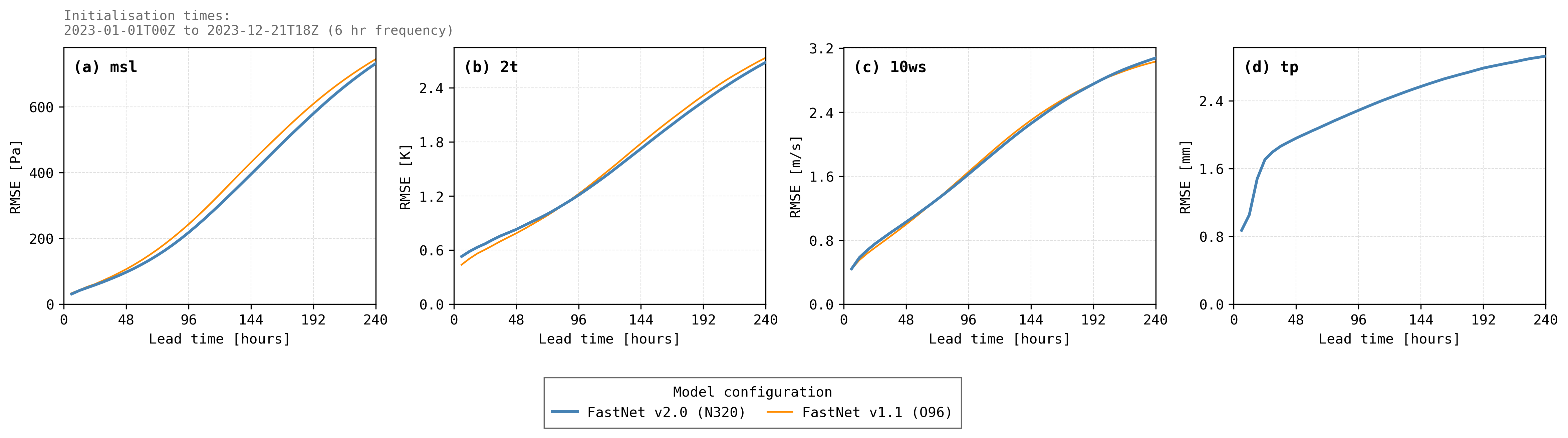}
    \caption{Global root-mean-square error (RMSE) as a function of forecast lead time for surface variables: (a) mean sea-level pressure (msl), (b) 2-m temperature (2t), (c) 10-m wind speed (10ws), and (d) total precipitation (tp). Statistics are computed from forecasts initialised every 6 hours between 1 January and 21 December 2023. Forecasts for both models were regridded to 1.5 degrees using bilinear interpolation. FastNet v2.0 (blue) exhibits consistently lower RMSE than FastNet v1.1 (orange) for mean sea-level pressure across most lead times, with smaller but still noticeable improvements for 2-m temperature. Performance for 10-m wind speed is broadly comparable between model versions, with a slight advantage to FastNet v2.0 at shorter and medium lead times.}
    \label{fig:RMSE_surface_v_1_1}
\end{figure}

\begin{figure}[H]
    \centering
    \includegraphics[width=1\linewidth]{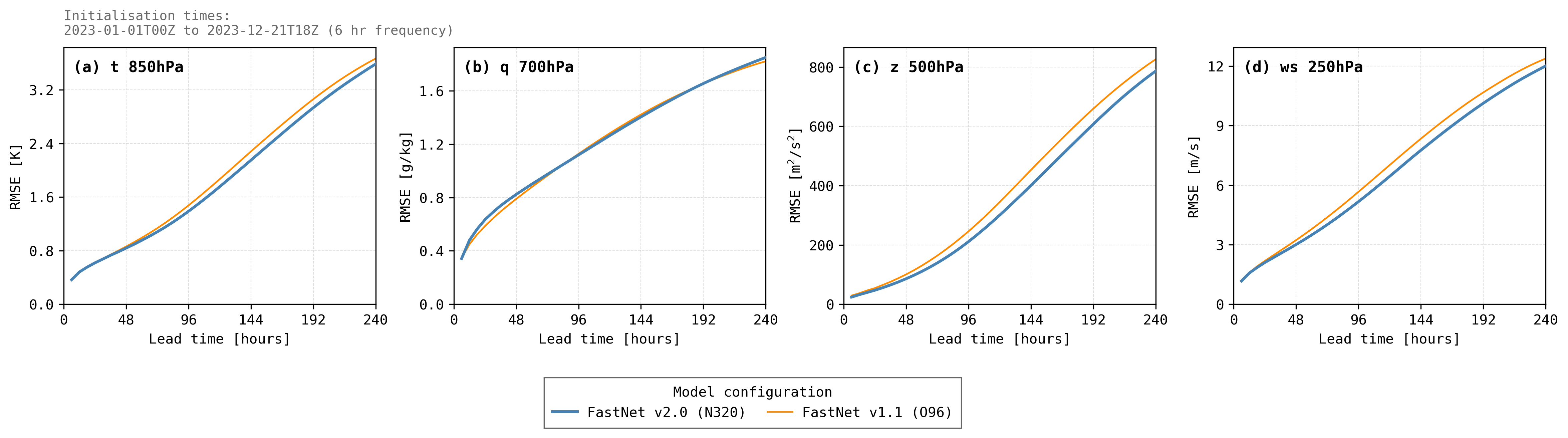}
    \caption{Global RMSE as a function of forecast lead time for upper-air variables: (a) temperature at 850 hPa (t850), (b) specific humidity at 700 hPa (q700), (c) geopotential at 500 hPa (z500), and (d) wind speed at 250 hPa (ws250). Statistics are computed from forecasts initialised every 6 hours between 1 January and 21 December 2023. Forecasts for both models were regridded to 1.5 degrees using bilinear interpolation. FastNet v2.0 (blue) demonstrates improved skill relative to FastNet v1.1 (orange) for temperature, geopotential height, and upper-level wind speed, with the largest gains observed for 500~hPa geopotential and 250~hPa wind speed at medium and longer lead times. Humidity skill at 700 hPa is broadly unchanged between model versions. These results indicate that FastNet v2.0 delivers the most substantial improvements in the representation of large-scale atmospheric structure and upper-level dynamics.}
    \label{fig:RMSE_upper_v_1_1}
\end{figure}

We compare the predictive skill of FastNet v2.0 against FastNet v1.1 measured by root mean-square error (RMSE; Appendix~\ref{app:metrics}) using forecast valid times for the entirety of 2023 regridded to 1.5 degrees via bilinear interpolation with performance for surface variables shown in Fig.~\ref{fig:RMSE_surface_v_1_1} and upper-air variables in Fig.~\ref{fig:RMSE_upper_v_1_1}.

RMSE comparisons are made for a range of atmospheric and surface variables predicted by FastNet v1.1 and FastNet v2.0. FastNet is initialised using ERA5 data from 2023 and evaluated against ERA5. Relative skill is determined by computing RMSE for both models. FastNet 2.0 shows improved performance with lower RMSE across all surface and pressure-level variables for the evaluation year with the largest improvements observed for 500~hPa geopotential and 250~hPa wind speed at longer lead times. Total precipitation is predicted using FastNet v2.0 only because FastNet v1.1 was not trained to forecast precipitation.

Surface and upper-air RMSE results are summarised in Figs.~\ref{fig:RMSE_surface_v_1_1} and \ref{fig:RMSE_upper_v_1_1}. We also compare both FastNet v2.0 and FastNet v1.1 using the ACC metric (Appendix~\ref{app:metrics}) globally and for several sub-regions in Fig.~\ref{fig:ACCv1p1}.

Comparisons are made for the same regions and variables as described in Appendix~\ref{app:metrics}. As shown in Fig.~\ref{fig:ACCv1p1} FastNet v2.0 delivers widespread improvements in RMSE across most upper-air variables through the 10-day forecast with notably strong gains compared to FastNet v1.1 for humidity (q) at 50 and 100 hectopascals (hPa), geopotential height (z), wind speed (ws), and wind vector (wv). Wind vector error is computed as
\begin{equation}
    wv = \sqrt{(u_p - u_t)^2 + (v_p - v_t)^2}
\end{equation}

The largest improvements in RMSE are seen in the Tropics. At short lead times, FastNet v2.0 shows degraded RMSE for surface winds (10u, 10v, 10ws, 10wv), near-surface temperature and humidity (2t, 2d), and for winds/humidity at some upper levels. These fields have substantial small-scale variability; the wavelet-based FastNet v2.0 tends to retain more fine-scale structure at short lead times, which can increase pointwise error even when the spatial detail is more realistic. Conversely, the comparatively improved RMSE of FastNet v1.1 in some regions is plausibly explained by stronger implicit smoothing (from its coarser effective resolution and/or training objective), which suppresses small-scale variance and can reduce RMSE. ACC broadly mirrors the RMSE behaviour, with exceptions for surface pressure, humidity at 50~hPa, and tropical geopotential height.

\begin{figure}[H]
    \centering
    \includegraphics[angle=90,origin=c,width=1\linewidth]{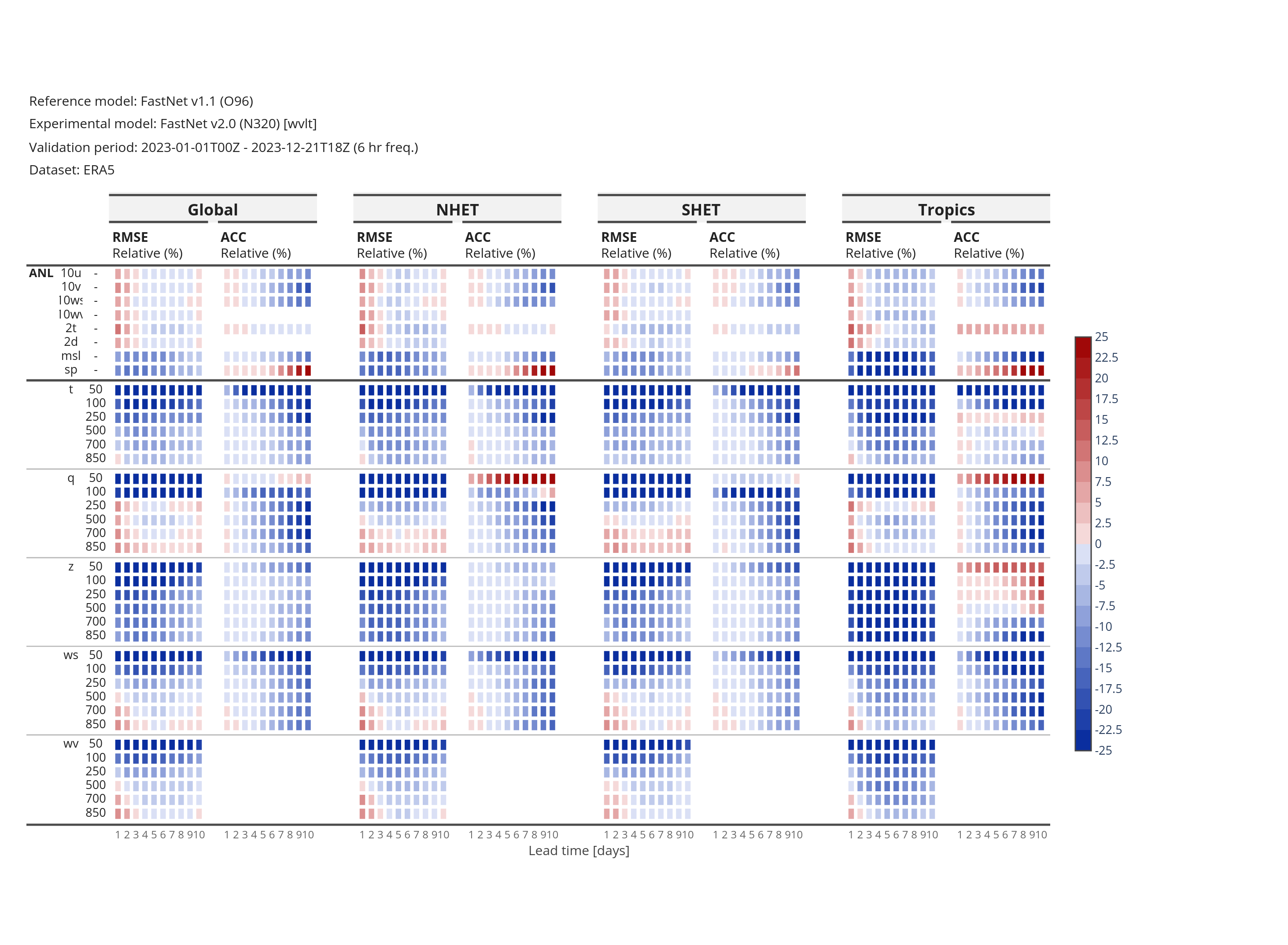}
    \caption{\textbf{Relative skill scorecard comparing }\textbf{FastNet} \textbf{v2.0 (N320) against }\textbf{FastNet}\textbf{ v1.1 (O96) }\textbf{across surface and upper-air variables for global, }\textbf{Northern Hemisphere }\textbf{extratropics}\textbf{ (NHET), }\textbf{Southern Hemisphere }\textbf{extratropics}\textbf{ (SHET), and }\textbf{tropical regions. }Colours indicate percentage changes relative to the reference model, with blue denoting improvements (reduced RMSE or increased ACC) and red denoting degradations.}
    \label{fig:ACCv1p1}
\end{figure}

\subsection{Comparisons with Met Office Operational Global Model}
\label{sec:GMcomp}

\begin{figure}[H]
    \centering
    \includegraphics[width=1\linewidth]{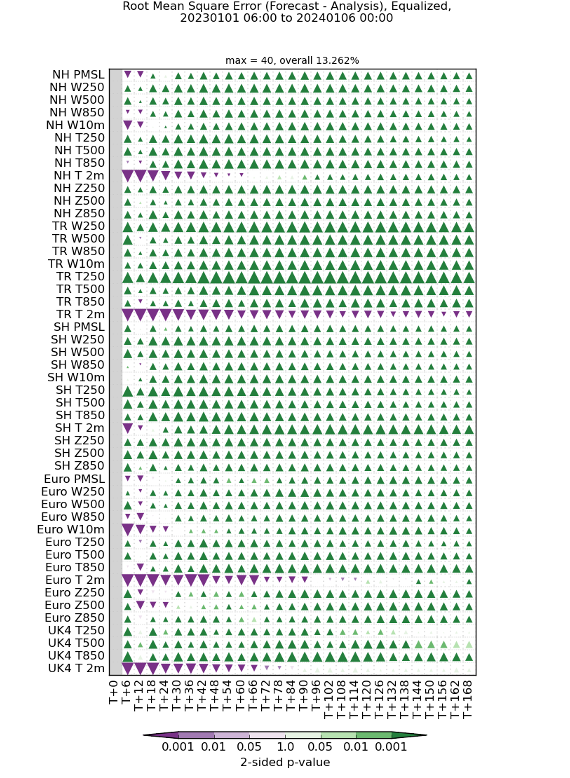}
    \caption{\textbf{Scorecard comparing RMSE for FastNet v2.0 against the Met Office operational global deterministic forecast for a variety of regions (NH = Northern Hemisphere extratropics, TR = Tropics, SH = Southern Hemisphere extratropics, Euro = Western and Central Europe, UK4 = United Kingdom and Ireland) and a variety of variables (PMSL = Mean Sea Level Pressure, W = Wind, T = Temperature, Z = geopotential height, and the numbers indicate pressure level or height above ground).} Green upward triangles indicate improvements, and purple downward triangles indicate degradations. The area of the triangle indicates the percentage change in RMSE (with a triangle filling the whole box representing a change of at least +/-40\%) and the shade of green or purple indicates statistical significance. FastNet v2.0 is verified against ERA5 analysis, whereas the Met Office model is verified against its own analysis. Only forecasts initialised at 00Z every 3 days between 1st January 2023 and 30th December are included. Forecasts have been regridded bilinearly to 1.5 degrees.}
    \label{fig:scorecardvsUM}
\end{figure}

Using the FastNet Evaluation team's evaluation workflow, FastNet v2.0 is evaluated against the Met Office's operational global deterministic model. Figure \ref{fig:scorecardvsUM} shows the percentage change in RMSE for a variety of variables and regions as a function of lead time for forecasts initialised at 00Z every 3 days during 2023, computed on a 1.5 degree regular grid. FastNet v2.0 results are verified against ERA5 while the Met Office global forecast is verified against its own analysis. FastNet v2.0 displays significantly reduced RMSE (increased skill, green upwards triangles) for the majority of variables, pressure levels, domains, and lead times, with an average of 13.3\% improvement between FastNet v2 versus the Met Office global forecast over all variables on the scorecard. Compared to the Met Office model, FastNet v2.0 exhibits increased RMSE (reduced skill, purple downwards triangles) for surface temperature in the Tropics throughout the forecast period and other domains at shorter lead times. A small number of other variables also show worse skill in FastNet v2.0 over the first 12 hours of the forecast.

\subsection{Surface Winds}
\label{sec:surfacewinds}
\begin{figure}[H]
    \centering

    \begin{subfigure}{\textwidth}
        \centering
        \includegraphics[width=\linewidth,height=0.23\textheight,keepaspectratio]{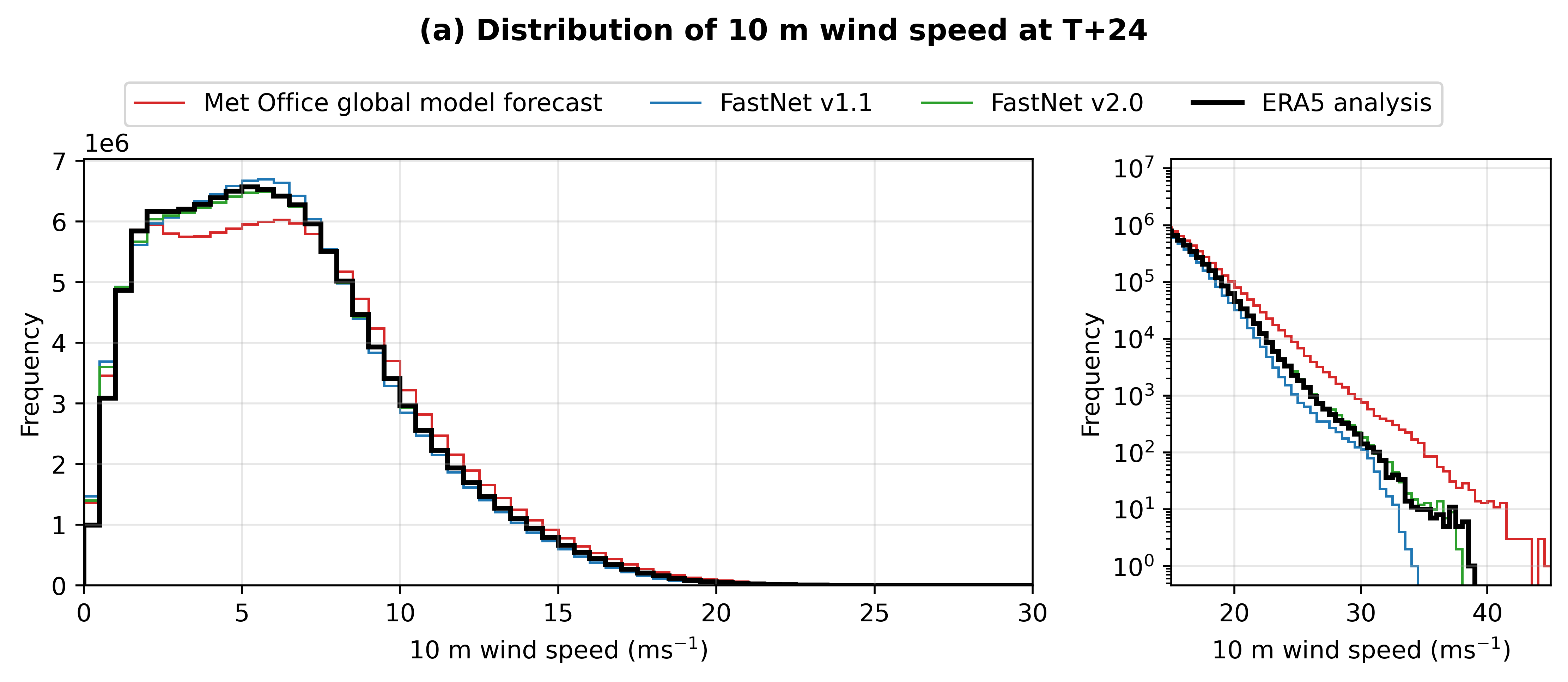}
    \end{subfigure}

    \begin{subfigure}{\textwidth}
        \centering
        \includegraphics[width=\linewidth,height=0.23\textheight,keepaspectratio]{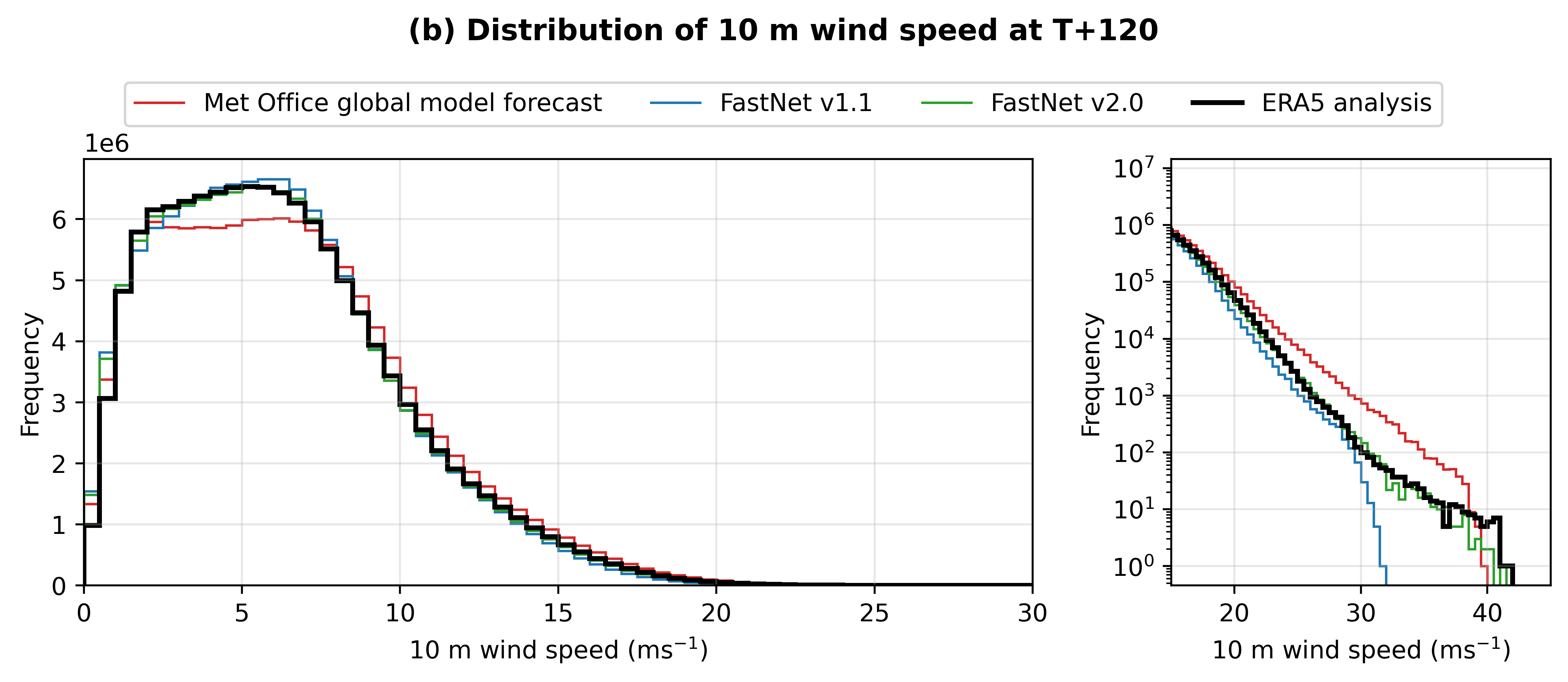}
    \end{subfigure}

    \begin{subfigure}{\textwidth}
        \centering
        \includegraphics[width=\linewidth,height=0.23\textheight,keepaspectratio]{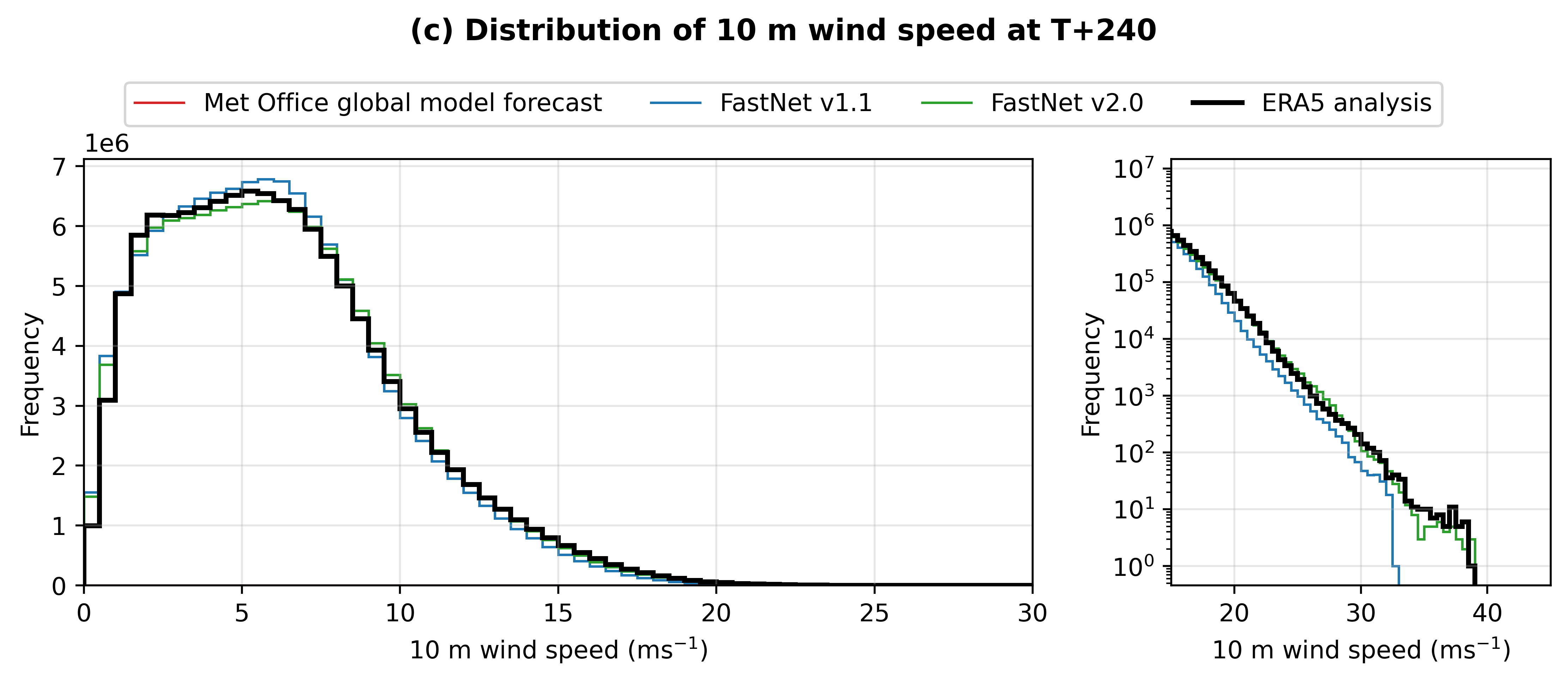}
    \end{subfigure}

    \caption{Histograms of 10 m wind speed at different forecast lead times, comparing ERA5 analysis with FastNet variants and the Met Office Global Model. The right-hand panel shows a zoom on the tail of the distribution and the y-scale is logarithmic. Note there is no Met Office global forecast at T+240~h because the model did not run out to 10 days in 2023.}
    \label{fig:windspeed-hists}
\end{figure}

The distribution of 10\,m wind speeds for FastNet v2.0, FastNet v1.1 and the Met Office global model forecast, alongside ERA5 analysis, is shown in Figure \ref{fig:windspeed-hists} for three different lead times. FastNet v2.0 accurately captures the ERA5 wind-speed distribution across all forecast ranges, including the heavily-populated moderate-wind regime and the high-wind tail. Relative to FastNet v1.1, FastNet v2.0 maintains a closer match to ERA5 in the tails, while preserving comparable skill in the central distribution. Agreement remains strong from T+24 to T+240, with little evidence of distributional drift or variance inflation at extended lead times. The highest wind speeds in FastNet 1.1 are slightly reduced at longer lead times, likely as a result of smoothing.

The Met Office global model exhibits a broader wind-speed distribution and a substantially heavier upper tail than ERA5 across lead times, predicting a larger proportion of strong-wind events, attributed to its increased resolution. These differences should not be treated as forecast deficiencies, but rather as a reflection of differing underlying model input distributions and effective resolutions. Overall, these results demonstrate that FastNet v2.0 produces well-calibrated surface wind-speed statistics out to T+240.

\clearpage

\subsection{Tropical Cyclone Forecast Verification}
\label{sec:TCver}

\begin{figure}[H]
    \begin{subfigure}{\textwidth}
        \centering
        \includegraphics[width=\linewidth]{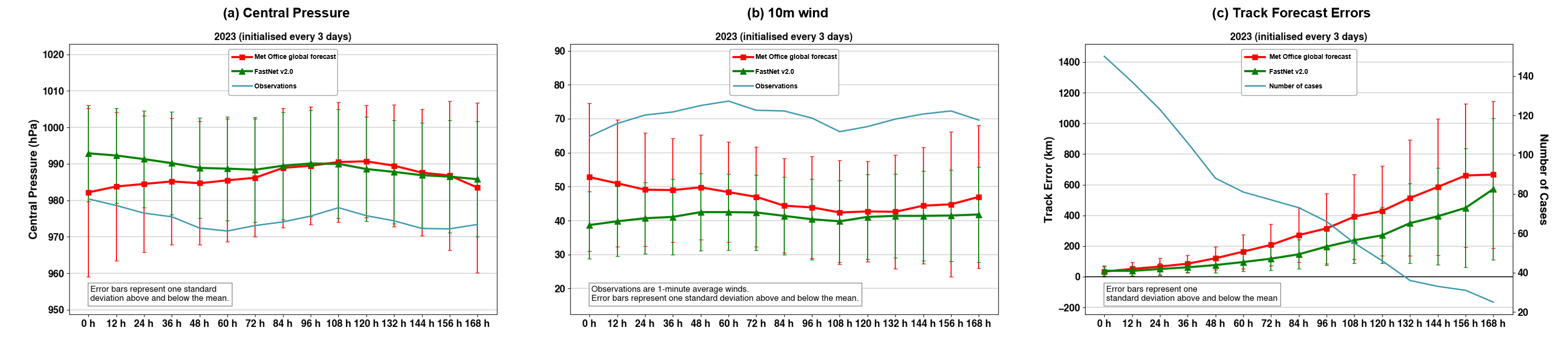}
    \end{subfigure}

    \begin{subfigure}{\textwidth}
        \centering
        \includegraphics[width=\linewidth]{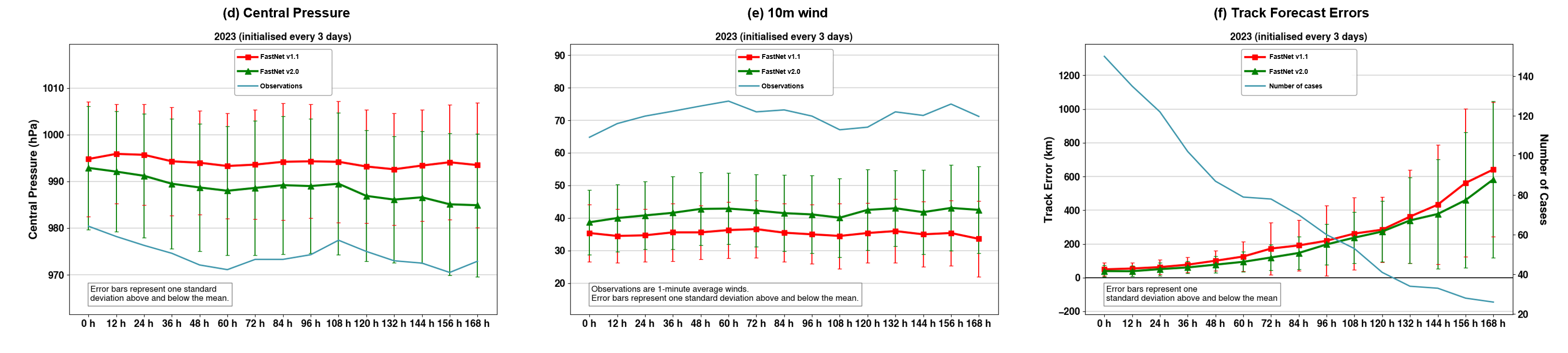}
    \end{subfigure}

    \caption{Central MSLP (left), 10-m wind (middle) and track error (right) as a function of forecast lead time comparing (a-c) FastNet v2.0 against Met Office global model and (d-f) FastNet v2.0 against FastNet 2.1. Statistics produced as in \cite{heming2017tropical}.}
    \label{fig:TCs}
\end{figure}

The skill of FastNet v2.0 in predicting tropical cyclone characteristics during the 2023 season is evaluated using forecasts initialised every three days, and compared with the Met Office global model and FastNet v1.1 (Figure \ref{fig:TCs}). Cyclone tracking and verification follow the methodology described in \cite{heming2017tropical}, with a focus on central pressure, 10~m wind speed, and track forecast error. One limitation of the analysis presented here is that it only takes into account tropical cyclones that are matched between model versions.

Beyond forecast lead times of three days, the FastNet v2.0 central pressure forecast is comparable to the Met Office global model (Figure \ref{fig:TCs}a), although neither model is deep enough compared to observations. It is also known that ERA5 estimates of cyclone depth tend to be too weak on average, so the lack of intensity is likely even greater than the figure suggests. The Met Office global model outperforms FastNet v2.0 at shorter lead times, although this is not surprising given its higher resolution. Both models underestimate 10~m wind speed (Figure \ref{fig:TCs}b), with the Met Office global model performing better, but only marginally beyond about day 4. Track error is lower in FastNet v2.0, especially at long lead times where it shows an average improvement of up to $\sim$200~km (Figure \ref{fig:TCs}c).

Figures \ref{fig:TCs}d and e show that FastNet 2.0 offers good improvement in the forecast of central pressure and 10~m wind compared to FastNet v1.1, with central pressure showing the greatest improvements at the longest lead times. Track error is also slightly improved in v2.0 by an average of around 50--100~km at the longest lead times.

Overall, FastNet 2.0 is shown to offer improved storm tracks over the physics-based Met Office global model. While the model produces a storm that is too weak, it is an improvement over v1.1 and approaches the skill of the Met Office global model at the longest lead times.

\subsection{Case Study: Storm Babet}
\label{sec:babet}
\begin{figure}[H]
    \centering
    \includegraphics[width=0.95\linewidth]{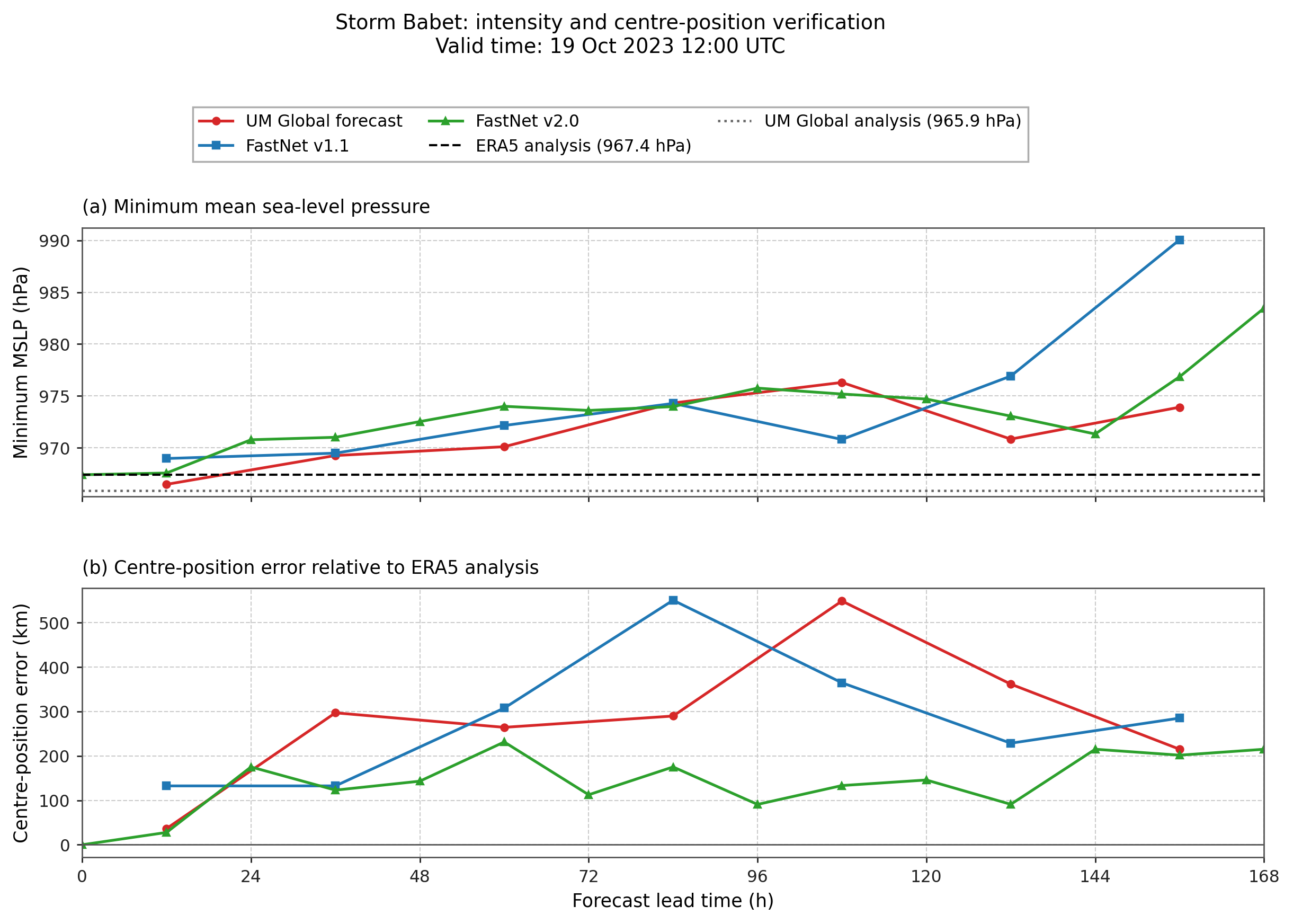}
    \caption{(a) Minimum mean sea level pressure and (b) error in position of the central low relative to ERA5 as a function of forecast lead time for a fixed valid time of 12:00~UTC on 19 October 2023 during Storm Babet.}
    \label{fig:babet_leadtime}
\end{figure}

\begin{figure}[H]
    \centering
    \includegraphics[width=0.95\linewidth]{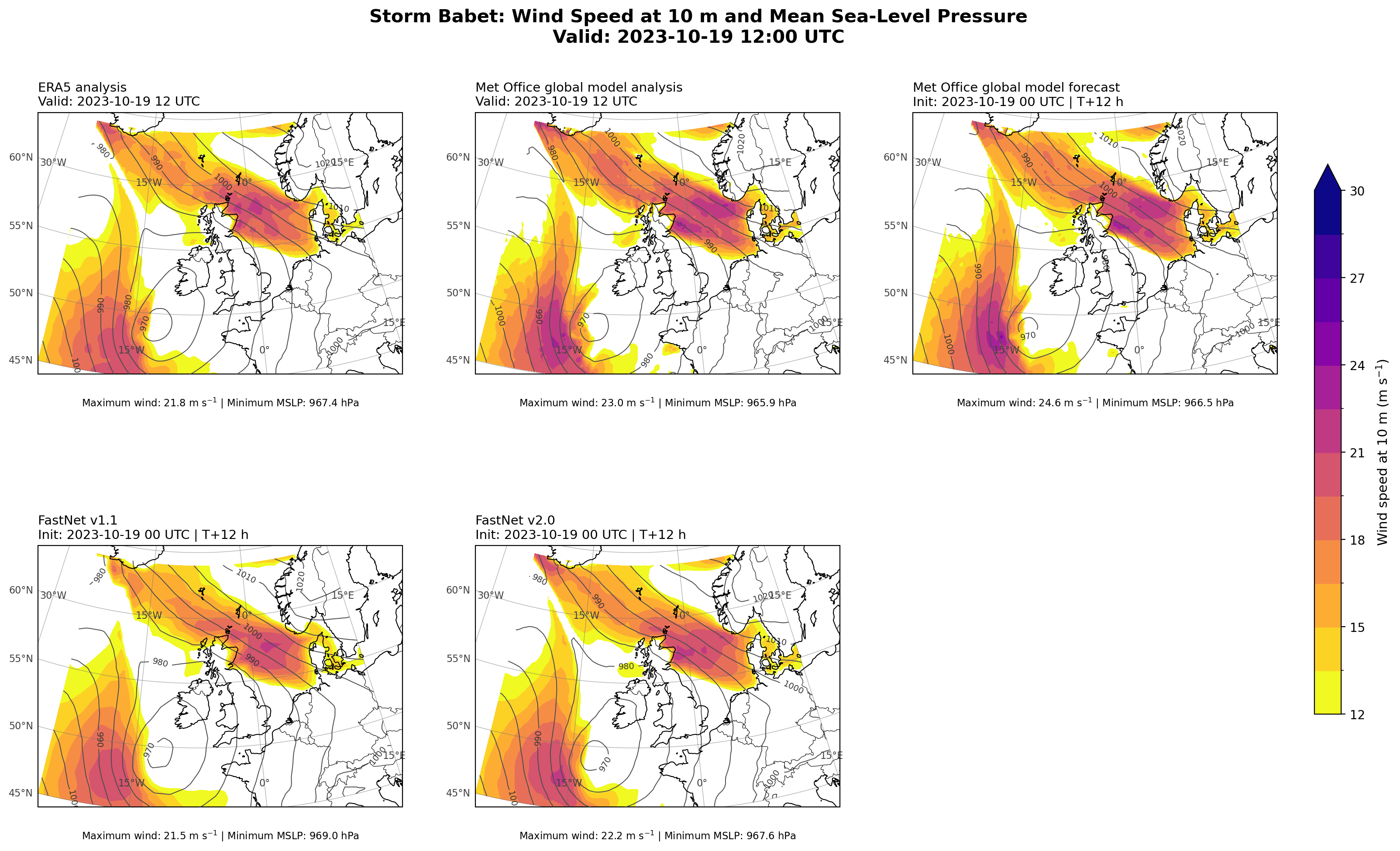}
    \caption{10m wind and mean sea-level pressure fields at T+12~h lead time, comparing FastNet configurations and the Met Office global forecast against ERA5 and UM Global reference analyses.}
    \label{fig:babet_t12}
\end{figure}

\begin{figure}[H]
    \centering
    \includegraphics[width=0.95\linewidth]{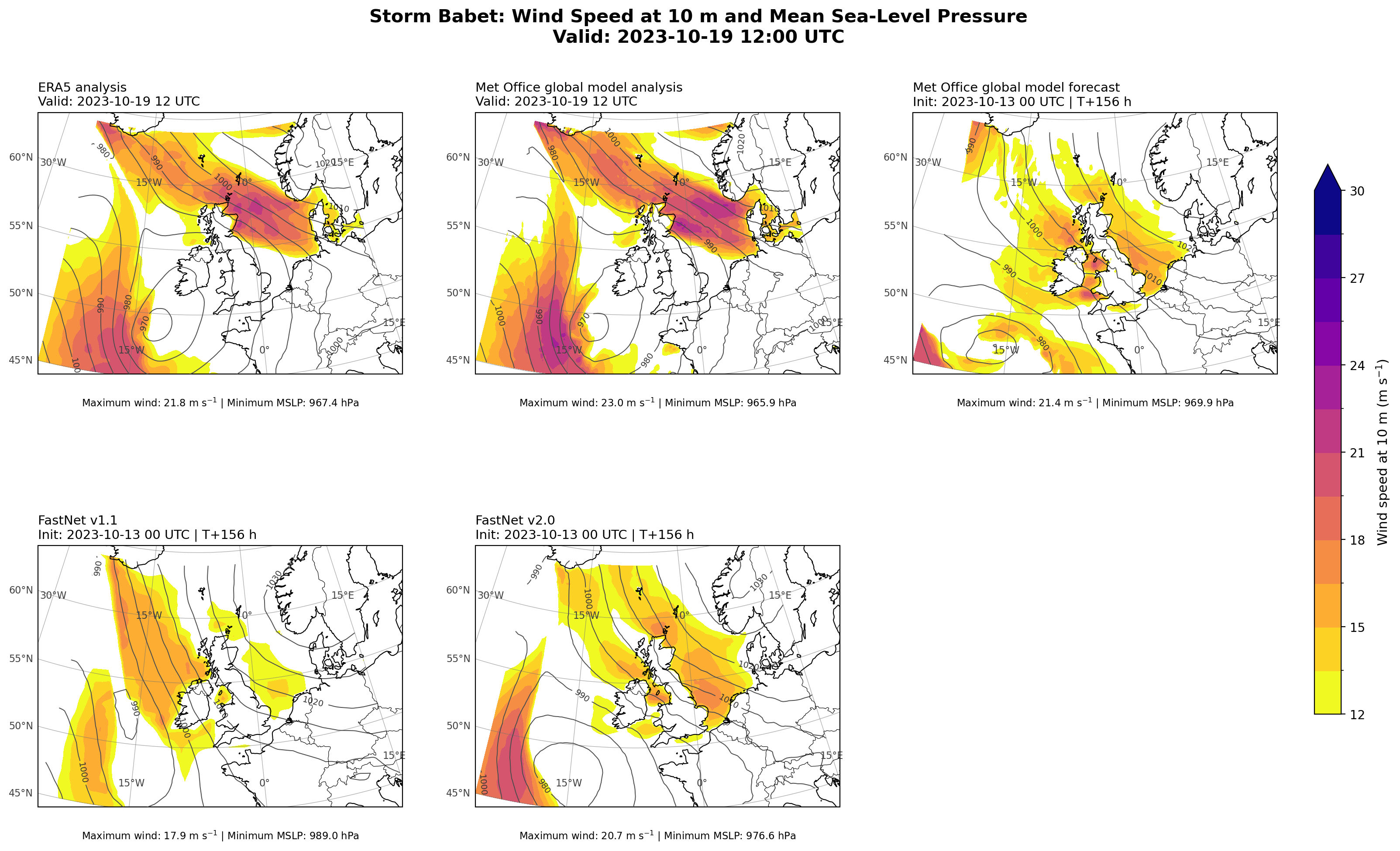}
    \caption{As in Figure \ref{fig:babet_t12} but for T+156~h.}
    \label{fig:babet_t156}
\end{figure}

Storm Babet provides a useful case study for assessing the representation of extratropical cyclone intensity, position, and near-surface wind fields. Figure~\ref{fig:babet_leadtime} summarises the minimum mean sea-level pressure (MSLP) and cyclone centre-position errors as the storm passed over the UK as a function of forecast lead time, while Figures~\ref{fig:babet_t12} and~\ref{fig:babet_t156} compare the corresponding wind and pressure fields at short (T+12 h) and long (T+156 h) lead times.

Analysis places Babet's minimum MSLP at approximately 966--967 hPa. At short lead times, all FastNet configurations, and the Met Office global model, forecast minimum pressures close to the analysed values (Figure~\ref{fig:babet_leadtime}a).  All models tend to weaken the cyclone with increasing lead time, producing minimum pressures several hectopascals higher than observed. FastNet v1.1 exhibits the largest intensity degradation at long lead times. In contrast, FastNet v2.0 retains a substantially deeper cyclone up to T+156 h. 

FastNet v2.0 models show substantial improvements in the prediction of the location of the centre of the low (Figure~\ref{fig:babet_leadtime}b). Across most forecast lead times, FastNet v2.0 exhibits considerably smaller cyclone-centre position errors than FastNet v1.1 and the Met Office global forecast. Position errors for FastNet v2.0 generally remain below 250 km even beyond 96 hours lead time, whereas the Met Office global model and v1.1 frequently exceed 300--500 km. 

Figure~\ref{fig:babet_t12} shows that, alongside accurate forecasts of cyclone location and intensity, all models realistically represent the cyclone structure and associated wind fields at a lead time of 12 hours. While FastNet v1.1 captures the large-scale circulation, it produces a slightly weaker cyclone with lower peak winds than the analyses. At the longer lead tine of T+156, the impact of the improvements in location and intensity of the cyclone in FastNet v2.0 produces improved wind forecasts relative to either FastNet v1.1 or the Met Office global model  (Figure~\ref{fig:babet_t156}). Improved performance of FastNet v2.0 over FastNet v1.1 was an expected finding as FastNet v1.1 was trained and operates at a lower resolution and therefore is not expected to predict such high intensity winds and low minimum pressures. 

\begin{figure}[H]
    \begin{subfigure}{\textwidth}
        \centering
        \includegraphics[width=0.95\linewidth]{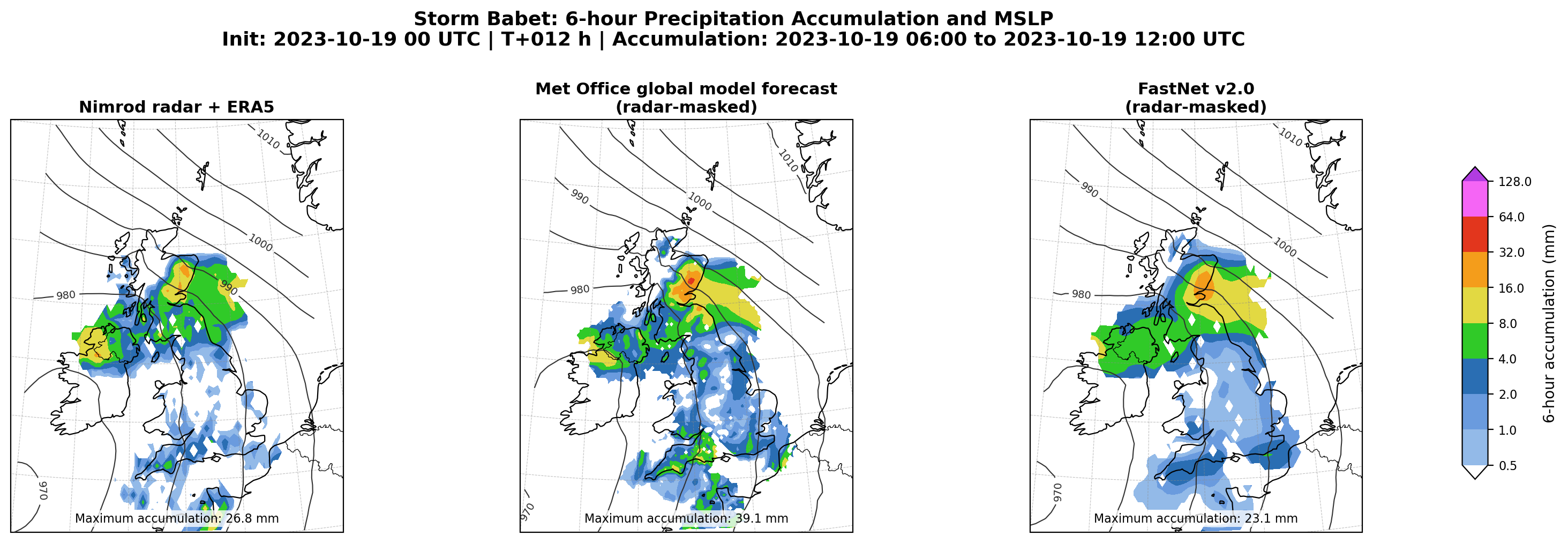}
        \caption{T+12~h}
    \end{subfigure}

    \begin{subfigure}{\textwidth}
        \centering
        \includegraphics[width=0.95\linewidth]{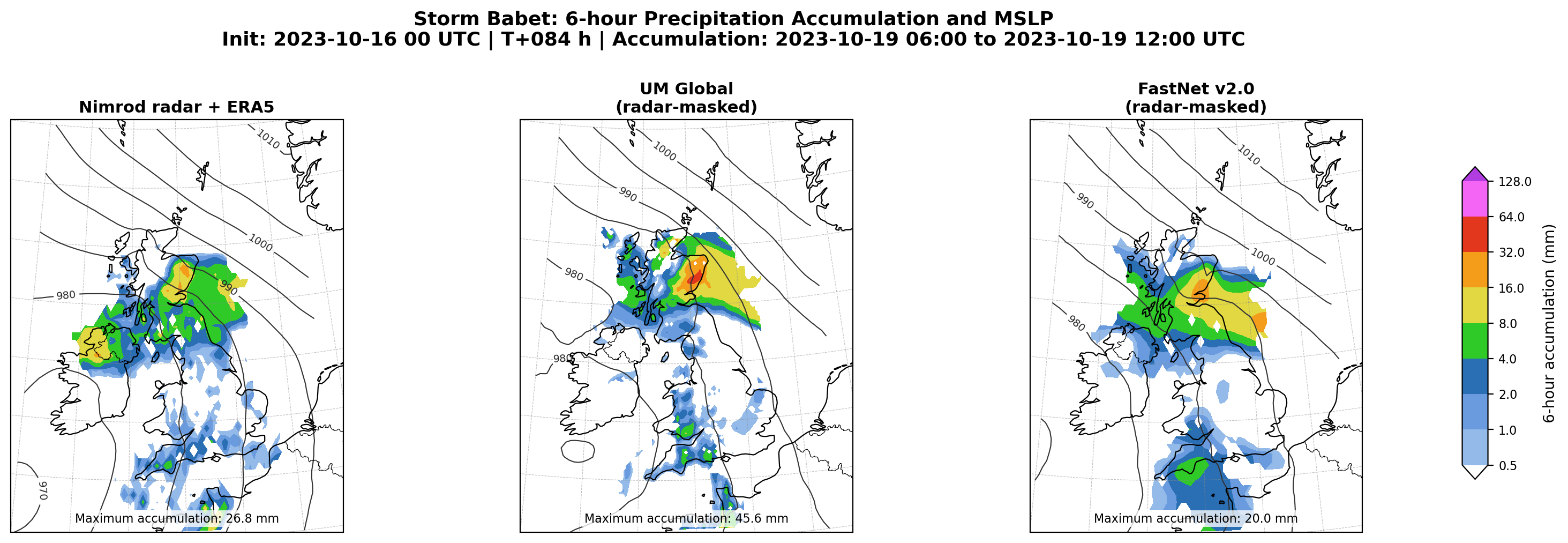}
        \caption{T+84~h}
    \end{subfigure}

    \begin{subfigure}{\textwidth}
        \centering
        \includegraphics[width=0.95\linewidth]{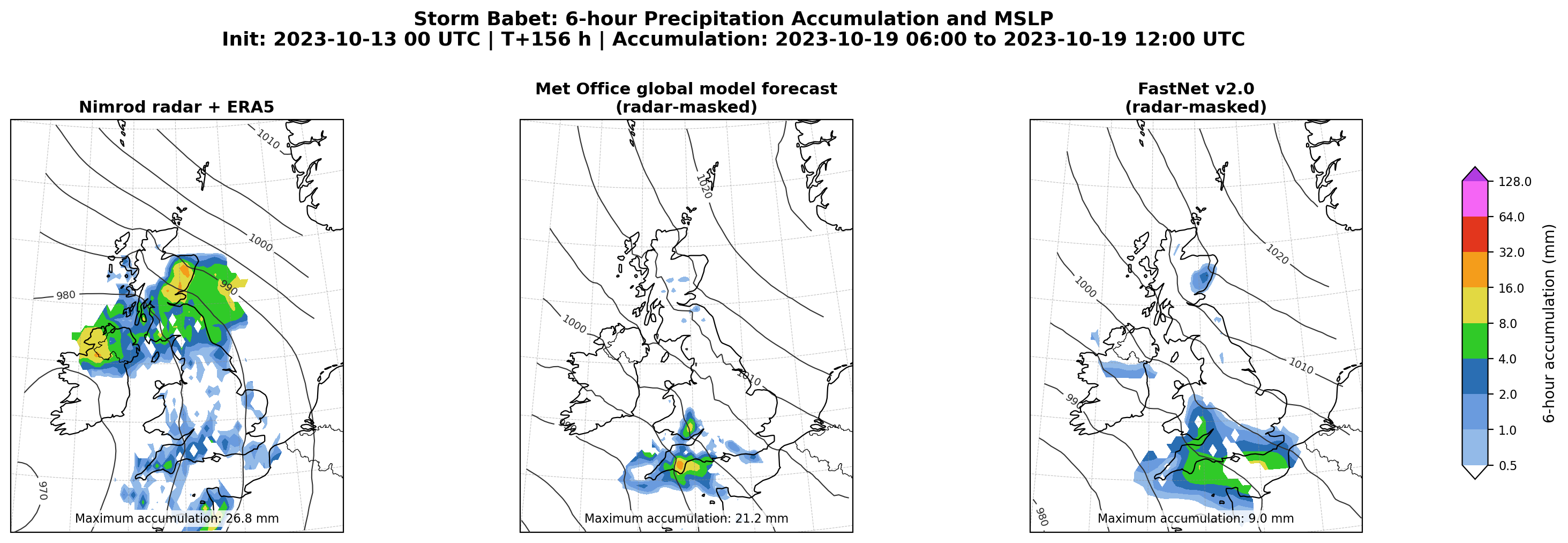}
        \caption{T+156~h}
    \end{subfigure}

    \caption{6-h accumulated precipitation between 06:00 and 12:00 UTC on 19 October 2023, as Storm Babet passed over the UK, at forecast lead times of (a) T+12~h, (b) T+84~h and (c) T+156~h. The left panels show Nimrod radar precipitation and ERA5 mean sea-level pressure (MSLP), the middle panels show Met Office global forecasts, and the right panels show FastNet v2.0 forecasts. Model precipitation is masked to the area covered by the radar}
    \label{fig:babet_precip}
\end{figure}

Although precipitation is not an input to FastNet v2.0, the model captures the overall precipitation pattern of Storm Babet well at short lead times (Figure~\ref{fig:babet_precip}(a)). However, areas of convective precipitation to the south are less well represented, as expected given the resolution of the N320 grid. At T+84 (and T+108, not shown), FastNet v2.0 correctly places the highest precipitation over eastern Scotland, consistent with observations (Figure~\ref{fig:babet_precip}(b)). By T+156, all FastNet models and the Met Office Global Model produce poor precipitation forecasts due to errors in the positioning of the low-pressure system (Figure~\ref{fig:babet_precip}(c)).

Overall, the Storm Babet case provides evidence that the FastNet v2.0 architecture can provide a substantial improvement in extratropical cyclone prediction relative to both FastNet v1.1 and the Met Office global forecast. The largest gains arise from improved prediction of the location of the central low. Further analysis is planned to understand how robust these results are across case studies.

\section{Conclusion}                                              

FastNet-2.0-det-global represents a significant step forward in the development of machine-learning weather forecasting demonstrating that a simpler model can be a better one. A graph-transformer architecture trained with a single dual-tree complex wavelet transform (DTCWT) loss produces global forecasts to 10 days at an effective resolution of approximately 31\,km that are skilful across a broad range of variables, lead times and verification metrics. They improve substantially on FastNet v1.1 and achieve approximately 13\% lower root mean square error (RMSE) on average than the operational Met Office global deterministic forecast (comparing FastNet verified against ERA5 and the Met office global model against its own analyses).
 
The wavelet loss is key to this simplicity. Adding the horizontal-gradient regularisation and alternative wind formulation used in FastNet v1.1 (the ``wvlt-hgr-aw'' configuration) produces forecast skill that is generally statistically indistinguishable from that obtained using the wavelet loss alone, but at substantially greater training cost. Thus, a single scale-aware objective provides the benefits of several specialised loss terms. FastNet-2.0-det-global uses this simpler formulation, combining comparable forecast performance with substantially lower training cost.
 
The gains carry through to high-impact weather. In tropical cyclone verification, FastNet-2.0-det-global performs comparably to ``wvlt-hgr-aw'', with only minor differences in intensity and track. For Storm Babet, both FastNet v2 models track the cyclone far better than FastNet v1.1 and the operational Met Office global forecast: centre-position errors generally stay below 250\,km beyond 96 hours, against 300--500\,km for the others. They also keep a more realistic cyclone intensity and surface wind field at extended lead times. These results indicate that the architectural changes introduced in FastNet-2.0-det-global, a combination of graph-transformer attention and a wavelet-based training objective, improve forecast quality while preserving computational efficiency.
 
Overall, FastNet-2.0-det-global improves forecast skill over FastNet v1.1 and is competitive with the operational GM across many metrics, while retaining practical training and inference costs. Implemented within the Anemoi framework, it provides the foundation for the global ensemble and regional FastNet models now in development. Its efficiency also creates opportunities for frequently updated forecasts and large ensembles, as well as downstream applications in renewable energy and the assessment of extreme heat, rainfall and wildfire risk, subject to appropriate evaluation, downscaling and local calibration. 

\section*{Acknowledgements}
The development of FastNet, including this work and its contributors, is funded by The Alan Turing Institute and the Met Office AWAKEN project. The AWAKEN project is led by the UK Met Office and is funded through the UK Government’s International Science Partnerships Fund (ISPF), with support from the Department for Business, Innovation, Science and Trade (DBIST) and the Foreign, Commonwealth and Development Office (FCDO). The authors acknowledge the use of resources provided by the Isambard-AI National AI Research Resource (AIRR). Isambard-AI is operated by the University of Bristol and is funded by the UK Government’s Department for Business, Innovation, Science and Trade (DBIST) via UK Research and Innovation; and the Science and Technology Facilities Council [ST/AIRR/I-A-I/1023]. The authors gratefully acknowledge all contributors to the Anemoi framework.The authors thank Zorica Jones, Kelly O'Meara, James Penn, Hannah Sweeney, and Monica Vakil-Dewar for their support in this work. 

\section*{Statement on the Use of Generative AI}
All results, analysis and scientific conclusions in this manuscript were produced by the authors, although Microsoft 365 Copilot was used to edit some analysis and plotting code. Microsoft 365 Copilot was used for editorial assistance to improve clarity and readability

\appendix
\section{Verification metrics}
\label{app:metrics}
This appendix summarises the verification metrics used throughout Section~\ref{sec:results}.

\subsection{Verification lead times}
Unless stated otherwise, verification is performed over lead times from 12~h up to 240~h. For experiments initialised at 6-hourly cycles, verification lead times are sampled every 6~h from 6~h to 240~h.

\subsection{Verification regions}
Regional metrics are computed globally and over three latitude bands: Northern Hemisphere extratropics (NHET; $20\degree\mathrm{N}$--$90\degree\mathrm{N}$), Southern Hemisphere extratropics (SHET; $90\degree\mathrm{S}$--$20\degree\mathrm{S}$), and the Tropics ($20\degree\mathrm{S}$--$20\degree\mathrm{N}$).

\subsection{Root mean-square error (RMSE)}
For a given variable and level $l$, RMSE is computed as:
\begin{equation}
	{\rm RMSE}_l = \sqrt{\frac{1}{TIJ}\sum_{t}^{T}\sum_{i}^{I}\sum_{j}^{J}w_{i}(x_{tlij}-\hat{x}_{tlij})^2},
\label{eq:rmse}
\end{equation}
where $t,l,i,j$ refer to the time, level, latitude, and longitude indices of the given variable, $x$ is the forecast variable, $\hat{x}$ is the ground truth value, and $w_i$ is the latitude area weight.

\subsection{Anomaly correlation coefficient (ACC)}
ACC is computed as:
\begin{equation}
	{\rm ACC}_l=\frac{1}{T}\sum_{t}^{T}\frac{\sum_{i}^{I}\sum_{j}^{J}w_i(x_{tlij}-c_{tlij})(\hat{x}_{tlij}-c_{tlij})}{\sqrt{\sum_{i}^{I}\sum_{j}^{J}w_i(x_{tlij}-c_{tlij})^2}\sqrt{\sum_{i}^{I}\sum_{j}^{J}w_i(\hat{x}_{tlij}-c_{tlij})^2}}.
\label{eq:acc}
\end{equation}
where $c_{tlij}$ is the climatology for the given point, $t$ refers to both day of year and time of day, and $x$ and $\hat{x}$ represent the prediction and ground truth, respectively.

\subsection{Standard deviation of the analysis-forecast differences (SDAF)}
SDAF measures the spatial (or temporal) amplitude of how a forecast differs from climatology.

The forecast anomaly at each grid point (or time step) $i$ is defined as:
\begin{equation}
  f_{i}^{\prime}=F_{i}-C_{i},
\label{eq:sdaf_anom}
\end{equation}
where $F_i$ is the forecast value and $C_i$ is the climatological mean.

The area-weighted mean anomaly is:
\begin{equation}
    \overline{f^{\prime}} = \frac{\sum_{i=1}^{N} w_{i} f_{i}^{\prime}}{\sum_{i=1}^{N} w_{i}},
\label{eq:sdaf_mean}
\end{equation}
where $w_i$ is a spatial area weight ( $w_i = \cos(\mathrm{lat}_i)$ for regular latitude-longitude grids).

Finally, SDAF is computed as the square root of the area-weighted variance of the anomalies:
\begin{equation}
\mathrm{SDAF}=\sqrt{\frac{\sum_{i=1}^{N} w_{i}\left(f_i^{\prime}-\overline{f^{\prime}}\right)^2}{\sum_{i=1}^{N} w_{i}}}.
\label{eq:sdaf}
\end{equation}

\bibliographystyle{unsrt}
\bibliography{bib}

\end{document}